\documentclass[twocolumn]{aastex631}

\usepackage{amsthm}

\usepackage{booktabs} 
\newcommand{\signarcsec}{$^{\prime\prime}$}
\newcommand{\kmos}{KMOS\textsuperscript{3D}}
\newcommand{\sfrsd}{$\Sigma_\mathrm{SFR}$}

\newcommand{\sfrsdunit}{M$_\odot\mathrm{yr}^{-1}\mathrm{kpc}^{-2}$}

\newcommand{\nii}{[N\,\textsc{ii}]~$\lambda\lambda6548,6584$}

\newcommand{\ha}{H$\alpha$}
\newcommand{\naId}{Na~ID~$\lambda\lambda5890,5896$}
\begin{document}

\title{Ionized Gas Outflows in Individual Star-Forming Galaxies at $0.6<z<2.7$
}

\author[0009-0003-8182-1539]{Kantapon Jensangjun}
\affiliation{Department of Physics, Faculty of Science, Mahidol University, Bangkok 10400, Thailand}
\email{kantapon.jes@student.mahidol.edu}
\author[0000-0001-9189-7818]{Crystal L. Martin}
\affiliation{Department of Physics, Broida Hall, University of California at Santa Barbara, Santa Barbara, CA 93106, USA}
\author[0000-0002-0269-0135]{Suraphong Yuma}
\affiliation{Department of Physics, Faculty of Science, Mahidol University, Bangkok 10400, Thailand}
\email{suraphong.yum@mahidol.ac.th}
 
\begin{abstract}
We searched for ionized gas outflows in 329 individual star-forming galaxies at $0.6<z<2.7$, using integral-field spectroscopy from the \kmos\ survey. 
We identified 56 galaxies as outflow candidates by decomposing broad H$\alpha$ emission
from a beam-smeared rotating-disk model. The outflow detection fraction increases strongly with spectral sensitivity, from zero at integrated H$\alpha$ S/N $<13$ to 54\% at S/N $>26$. 
Ionized gas outflows are therefore common at these redshifts, and outflow fractions measured from low-S/N spectra may underestimate the true incidence.
At fixed S/N, the detection fraction increases with star formation rate surface density (\sfrsd), mainly because of smaller effective radii rather than higher SFR, suggesting that outflows break out of the disk more easily when star formation is compact.
The maximum outflow velocity correlates moderately with SFR, $v_{\rm max}\propto
\mathrm{SFR}^{0.11\pm0.04}$, but not with \sfrsd. It is implied that outflow velocities may be set by the intense star formation, which are probably diluted in galaxy-averaged \sfrsd.
The ionized mass-loading factor decreases with stellar mass,
$\eta_\mathrm{ion}\propto M_\star^{-0.32\pm0.12}$, consistent with shallower gravitational potentials allowing more gas to escape.
The outflow velocities derived from H$\alpha$ emission and low-ionization absorption show no significant correlation among the 11 galaxies with both measurements, unlike the correlation found in local starbursts. Our results suggest that emission and absorption lines in extended disks at $z\sim2$ may trace different parts of the outflow rather than the same flow at different radii.
\end{abstract}


\section{Introduction} \label{sec:intro}

%Importance of outflows in galaxy evolution
%Galactic outflows are crucial processes in galaxy formation and evolution, transferring energy and momentum from the interstellar medium (ISM) to the circumgalactic medium (CGM), and hence regulating star formation \citep{silk_1998,Veilleux_2005}.
%These outflows are primarily driven by massive stars (stellar winds and supernovae) or by active galactic nuclei (AGN), which deposit kinetic energy into the ISM \citep{DiMatteo_2005,Somerville_2015}.
%Outflow impact on CGM
%This feedback governs galaxy's growth in several aspects. 
%First, outflows can directly deplete the cold gas reservoir required to fuel subsequent star formation.
%Second, outflows deposit metal-enriched, shock-heated gas into the CGM physically preventing the further accretion of pristine cold gas onto the galaxy and suppressing star formation on longer timescales \citep{Chisholm_2018}.
%Cosmological simulations have demonstrated that such outflow feedback is strictly required to reproduce the observed galaxy luminosity function at both the faint-end slope and bright-end cutoff \citep{Croton_2006,Bower_2006}.
%Using data from the Cosmic Origins Spectrograph (COS) on the Hubble Space Telescope
%(HST) to probe CGM in local star-forming  galaxies (star-forming galaxies), \cite{Heckman_2016} reported direct %evidence of this global interaction between CGM and outflows.

%%%%%%%%%%%%%%%  Suggested Version to replace 1st paragraph %%%%%%%%%%%%%%%%%%%%%%%%%%%%%%%%%%%%%%%%%%%%%%%%%%%%%%%%%%%%%%%
% PLEASE ADD THE FULL CITATIONS WITH \CITE
Galactic outflows play a central role in galaxy formation and evolution. Without energy and momentum from stars and active galactic nuclei (AGN), star formation would convert too many baryons into stars, produce galaxies that were too massive, and over-enrich the interstellar medium with heavy elements \citep{Springel&Hernquist_2003,Oppenheimer_2008,Hopkins_2014,Muratov_2015}. This feedback shapes the global star formation history not only through mass ejection, but also 
by suppressing  gas accretion
\citep{Croton_2006,Bower_2006,Oppenheimer_2010}. The cycling of baryons between galaxies and their circumgalactic environment also deposits a significant mass of metals in galactic halos \citep{Peeples_2011,Tumlinson_2011,Bouche_2012,Jessika_2014,Chisholm_2018}, and
winds contribute significantly to the enrichment of the intergalactic medium \citep{Aguirre_2001b, Aguirre_2001a}.

Starbursts drive outflows primarily through the energy and momentum deposited by supernova explosions \citep{Chevalier_1985}. 
Radiation pressure also provides significant acceleration, particularly in dusty galaxies, during periods of a supermassive black hole (SMBH) accretion, and before massive stars explode in large numbers \citep{Murray_2005}. Many sub-grid descriptions used in cosmological models scale the momentum deposited by this mechanical and radiative feedback with galaxy properties.  %Some models suggest that much of the energy deposited by supernovae is radiated away by the cooling of a hot wind. 
Whether the sub-grid descriptions in cosmological simulations accurately describe the complex interaction with the interstellar medium is still unclear. 
Observational measurements of outflow properties therefore remain an important test of these numerical implementations.

%-------------------------------------------%--------------------------------------

%{\clm  The paragraphs that follow in this section need better organization. I'm leaving an outline here; each (*) is a paragraph.  Try to use what you've written (in the rest of the introduction) to fill in the following outline.  You'll need to read/study the literature a bit more; but I've given example references to make it straightforward.}

%{\clm
%* Observationally, these gas outflows have been directly imaged around nearby starbursts (HAM 1990; Martin 1998 apJ 506, 222; Martin 2002 (NGC 1569). Talk about warm gas coming from shell of swept up ISM and CGM. Talk about hot wind fluid being detected in X-rays. And cooling of that hot gas is another source of cool (~ 1e4 K) outflowing gas within the wind.  Note detections of  molecular gas and dust in winds. This cool gas is our most accessible tracer of outflows in sizeable samples because it imprints blueshifted resonance absorption lines and broad emission line wings in integrated spectra.}

Galactic outflows contain gas in multiple phases. The hot wind ($\sim10^6-10^7$K) can be detected through X-ray observations of nearby starbursts, while warm ionized gas is resolved into filaments and shells \citep{Heckman_1990,Martin_1998,Martin_2002}. 
Cooler phases of outflows additionally contain molecular gas and dust \citep{Lutz_2020,Thompson+Heckman_2024}.
While the warm and cool gas may account for much of the mass flux, hot gas can dominate the energy flux 
\citep{Veilleux_2005,Strickland&Heckman_2009}. 
Cool-to-warm outflowing gas imprints blueshifted absorption lines and broad optical emission-line wings on integrated galaxy spectra.
In nearby dwarf galaxies, \citet{Peng_2025} found that broad
components (FWHM~$\sim260~{\rm km\,s^{-1}}$) are consistent with expanding superbubble shells, whereas very broad components (FWHM~$\sim1200~{\rm km\,s^{-1}}$) arise in galactic winds, where cool gas interacts with the hot wind phase.
These signatures enable outflow identification across large samples, allowing us to quantify how outflow kinematics scale with galaxy's properties, including stellar mass (M$_\star$), star formation rate (SFR), and SFR surface density (\sfrsd). 
% However, these diagnostics probe only a narrow range in gas temperature within a multi-phase flow \citep{Fielding_2022,Kim_2020}.

The dependence of outflow velocity on galaxy's properties can help constrain how the gas is accelerated.
In energy-driven models, mechanical energy from supernovae produces a hot, pressurized wind that accelerates the cool-to-warm gas \citep{Chevalier_1985,Heckman_2017}.
The gas can also be accelerated by momentum transfer from the wind or by radiation pressure acting on dust.
In these momentum-driven winds, the outflow velocity reached by the gas clouds increases faster with SFR and \sfrsd\ than in the purely energy-driven scenario \citep{Thompson_2005,Newman_2012,Heckman_2017,Chu_2025}. 
These slopes describe how rapidly outflow velocity increases with
star-formation activity and can therefore help constrain the
driving mechanism.

Early studies of outflows in nearby star-forming galaxies found that outflow velocity ($v_\mathrm{out}$) broadly increases with SFR, although the measured slope depends on sample selection, gas phase, and velocity definition. 
Using \naId\ absorption, \citet{Martin_2005} measured the observed maximum outflow velocities at a given SFR with $v_\mathrm{out}\propto\mathrm{SFR}^{0.35}$ across a sample of starbursts to ultraluminous infrared galaxies ((U)LIRGs), and \citet{Rupke_2005} found a similar trend in (U)LIRGs.
Later studies found shallower relations: \citet{Chisholm_2015} measured $v_\mathrm{out}\propto\mathrm{SFR}^{0.081\pm0.022}$ for local star-forming galaxies, while \citet{Sugahara_2017} found a steeper dependence when using the maximum velocity in the blue-shifted wing of the absorption profile $v_\mathrm{max}\propto\mathrm{SFR}^{0.25}$.
% Recently, \citet{Xu_2022} measured a slope of $\sim0.22$ for low-z starbursts.
% Several studies find positive $v_\mathrm{out}-$SFR trends \citep{Martin_2005,Chisholm_2015,Xu_2022}. 
\citet{Heckman_2016} found that maximum outflow velocity ($v_\mathrm{max}$) correlated more strongly with \sfrsd\ when including compact starbursts with extreme outflow velocities. 
At higher redshift, the detection of broad absorption or emission line wings often requires spectral stacking due to the limited sensitivity of individual spectra.
Stacked rest-UV and near-UV absorption-line studies at $z\sim1-3$ often show that cool-gas outflows are common, and their average velocities increase with SFR, stellar mass (M$_\star$), or specific SFR (sSFR) \citep{Weiner_2009,Steidel_2010}.
Stacked optical emission-line spectra also suggest that the broad component becomes stronger and faster with SFR and \sfrsd\ \citep{Newman_2012,Davies_2019,FS_2019,Weldon_2024}.
% These studies have not established scaling relations in individual galaxies.
At $z\sim2$, \citet{Weldon_2022} reported a relation $v_\mathrm{max}\propto\mathrm{SFR}^{0.24}$ from rest-UV absorption lines in individual star-forming galaxies, but no significant relation with global \sfrsd.
Ionized-gas studies of individual galaxies generally show weak or absent scaling relations \citep{Genzel_2014,Weldon_2024, Liou_2026}.
However, this apparent difference between local and cosmic-noon
outflow scaling relations remains to be confirmed.
%However, using individual spectra at $0.4<z<1.4$, \citet{Erb_2012} reported that Fe II and Mg II outflow velocities increased with stellar mass at $2-3\sigma$, although with significant scatter. In addition, \citet{Martin_2012} found no significant correlation between projected Fe II or Mg II outflow velocities and M$_\star$, SFR, or sSFR. Blueshifted absorption was only detected in a minority of sightlines, implying that the absorbing gas must be collimated.
%Ionized-gas measurements show a similar difference between stacked and individual analyses.
%Stacked optical emission lines suggested that the broad component becomes stronger and faster with increasing SFR and \sfrsd\ \citep{Newman_2012,Davies_2019,FS_2019,Weldon_2024}, whereas measurements from individual emission-line detections exhibit substantially much scatter and weak or absent scaling relation \citep{Genzel_2014,Weldon_2024}. 
%\citet{Weldon_2022} reported a relation $v_\mathrm{max}\propto\mathrm{SFR}^{0.24}$ for individual star-forming galaxies at $z\sim2$---a slope close to the local absorption-line value, but found no significant correlation with global \sfrsd.
%The absorption measurements from MEGAFLOW found correlations between outflow velocity and SFR or \sfrsd\ \citep{Schroetter_2024}. However, these measurements probe gas along background-quasar sightlines, which are not equivalent to down-the-barrel absorption measurements.

%Outflow launching threshold
In addition to outflow kinematics, the intensity of star formation
may also influence whether an outflow is detected.
\citet{Heckman_2002} proposed an empirical threshold of \sfrsd $\sim0.1$ \sfrsdunit, above which outflows are common in local starbursts. This threshold is usually interpreted as the star formation
intensity required for winds to break out of the galactic disk.
At $z\sim2$, \citet{Newman_2012} reported an apparent threshold for strong outflows at \sfrsd $\sim1$ \sfrsdunit, based on the increase in the fraction of broad \ha\ emission.
In addition, \citet{FS_2019} found that the incidence of star-formation-driven outflows increases with \sfrsd, becoming prominent above $0.5-1$ \sfrsdunit.
However, these values may describe the emergence of prominent broad emission rather than a universal threshold for launching
outflows.
Moreover, \citet{Chu_2025} found that $\sim33\%$ of the spaxels with detected outflows lie below $0.1$ \sfrsdunit, and suggested that the local ratio \sfrsd$/\Sigma_\star$ predicts outflow
occurrence better than \sfrsd\ alone.
The fraction of individual galaxies with detected broad emission also varies widely,
from $\sim$10\% \citep{Weldon_2024} to $\sim$30\% in spectra with S/N $>50$
\citep{Liou_2026}, and depends on spectral sensitivity.
It remains unclear whether a common \sfrsd\ threshold for outflows exists in typical star-forming galaxies at cosmic noon.
In this paper, we study outflow scaling relations and incidence
in individual star-forming galaxies at $0.6<z<2.7$, using
near-IR integral-field spectroscopy from the \kmos\ survey,
obtained with KMOS at the Very Large Telescope (VLT).
For each galaxy, we tested for broad H$\alpha$ emission in excess of a rotating-disk model that includes beam smearing and instrumental broadening.
The cosmic star formation rate peaks at $z\sim2$ and subsequently
declines towards the present-day Universe
\citep{Madau_1998,Madau_2014}, making this an important epoch for investigating the role of stellar feedback.

The structure of this paper is as follows.
In Section~\ref{sec:data}, we describe the \kmos\ data and the parent sample selection. Sections~\ref{sec:hst-image}-\ref{sec:kin_maps} describe the galaxy properties, the spectral extraction, and the construction of the disk model. In Section~\ref{sec:spec_fitting}, we present the broad-component fitting and the outflow-candidate selection, and Sections~\ref{sec:velocity} and~\ref{sec:mass-outflow-rates} present the outflow velocities and mass outflow rates. In Section~\ref{sec:discussion}, we discuss the outflow incidence, the scaling relations of outflow velocity and mass loading with galaxy properties, the comparison with low-ionization absorption-line kinematics, and the comparison with the traditional two-Gaussian decomposition. We summarize our conclusions in Section~5. Throughout this work, we assume a flat $\Lambda$CDM cosmology with $H_0=70$~km~s$^{-1}$~Mpc$^{-1}$, $\Omega_m=0.3$, and $\Omega_\Lambda=0.7$.

\section{Data and Sample}
\label{sec:data}

\subsection{Data}
The samples used in this study were retrieved from \kmos\ survey \citep{Wisnioski_2019,Wisnioski_2015}, which was conducted over 75 guaranteed time observing (GTO) nights using the KMOS IFU instrument at the VLT.
All KMOS targets are selected from the 3D-HST grism Treasury Survey \citep{Skelton_2014,Momcheva_2016}. 
The complete \kmos\ catalog consists of $739$ galaxies in the redshift range of $0.6<z<2.7$ in COSMOS, GOODS-S, and UDS fields \citep{Skelton_2014, Momcheva_2016}. 
These targets were selected primarily based on a limiting magnitude of $K_s<23$, and $\log(M_\star/M_\odot)>9.0$. 
The observations were obtained under a median seeing of FWHM $\sim 0.55$\signarcsec, with median on-source integration times of 5.0, 8.5, and 8.7 hr in the $YJ$, $H$, and $K$ bands for galaxies at $z\sim0.9, 1.4,$ and $2.3$, respectively, where \ha\ is observed.
The KMOS datacubes have a spatial size of 0.2\signarcsec\ per spaxel, and the average spectral resolution of $R=3515,\ 3975,$ and $3860$ in those bands, respectively.

We adopted the redshifts ($z$), stellar masses ($M_\star$), dust extinctions ($A_V$), and star formation rates (SFR) for all galaxies from the final \kmos\ catalog \citep{Wisnioski_2019}.
The redshifts in the catalog were measured from the HST/WFC3 grism spectroscopy or adopted from previously available spectroscopic measurements.
Stellar masses and dust extinctions were derived from the SED fitting following \citet{Wuyts_2011}, using the multi-wavelength photometric catalogs of \citet{Skelton_2014}, which span the observed optical wavelengths to 8 $\mu$m.
The fits used the \citet{BC_2003} stellar population models assuming solar metallicity, either constant or exponentially declining star formation history (SFH), the \citet{Calzetti_2000} dust attenuation law, and the \citet{Chabrier_2003} initial mass function (IMF). 
SFRs were derived using the ladder of SFR indicators described by \citet{Wuyts_2011a}. 
For galaxies detected in at least one of the infrared bands between 24 and 160 $\mu$m, the total SFR was calculated as the sum of the UV and IR contributions. For galaxies without an infrared detection, the SFR is adopted from the SED fitting.
The KMOS$^{\rm 3D}$ datacubes are publicly available and were retrieved from the survey 
website.\footnote{\url{https://www.mpe.mpg.de/ir/KMOS3D/data}}

\subsection{Sample selection}
\label{sec:sample}
We applied the following selection criteria to define our samples.

\begin{enumerate}
    \item Galaxies must have secure redshifts $z_{\rm catalog}$ (FLAG\_ZQUALITY=0 and $z_{\rm catalog} > 0$) from prior spectroscopic or grism observations in the 3D-HST catalog \citep{Skelton_2014,Momcheva_2016}. This left 534 galaxies.
    \item To avoid contamination, we excluded galaxies with an additional source detected within the same field of view of $2.8^{\prime\prime}\times2.8^{\prime\prime}$ \citep{Sharples_2013} by requiring FLAG\_ADDGALDET=0. 
    This left 490 galaxies. 
    %Each KMOS IFU covers a field of view of $2.8^{\prime\prime}\times2.8^{\prime\prime}$ \citep{Sharples_2013}. 
    \item We removed 57 galaxies identified as AGN from X-ray, mid-infrared, or radio observations (Appendix~\ref{appendix:multi_wave_data}). Note that we removed AGN contaminants based only on the available multiwavelength catalogs; the sample might still contain low-luminosity or optically selected AGNs at this stage. These AGNs will be further investigated in a later study.
    %Based on the available multiwavelength catalogs, we cross-matched the obtained galaxies with the AGN ancillary catalogs described in Appendix~\ref{appendix:multi_wave_data}. 
    This left 433 galaxies as our parent sample.
\end{enumerate}

\section{Analysis and Results}
\label{sec:results}

\subsection{Physical properties of galaxies}
\label{sec:hst-image}

%To examine how outflow properties depend on their host galaxies, we adopted the redshifts ($z$), stellar masses ($M_\star$), star formation rates (SFR), and F160W semi-major-axis effective radii ($R_{\rm e,F160W}$) from the final \kmos\ catalog \citep{Wisnioski_2019}.

\begin{figure}[tp]
    \centering
    \includegraphics[width=0.45\textwidth]{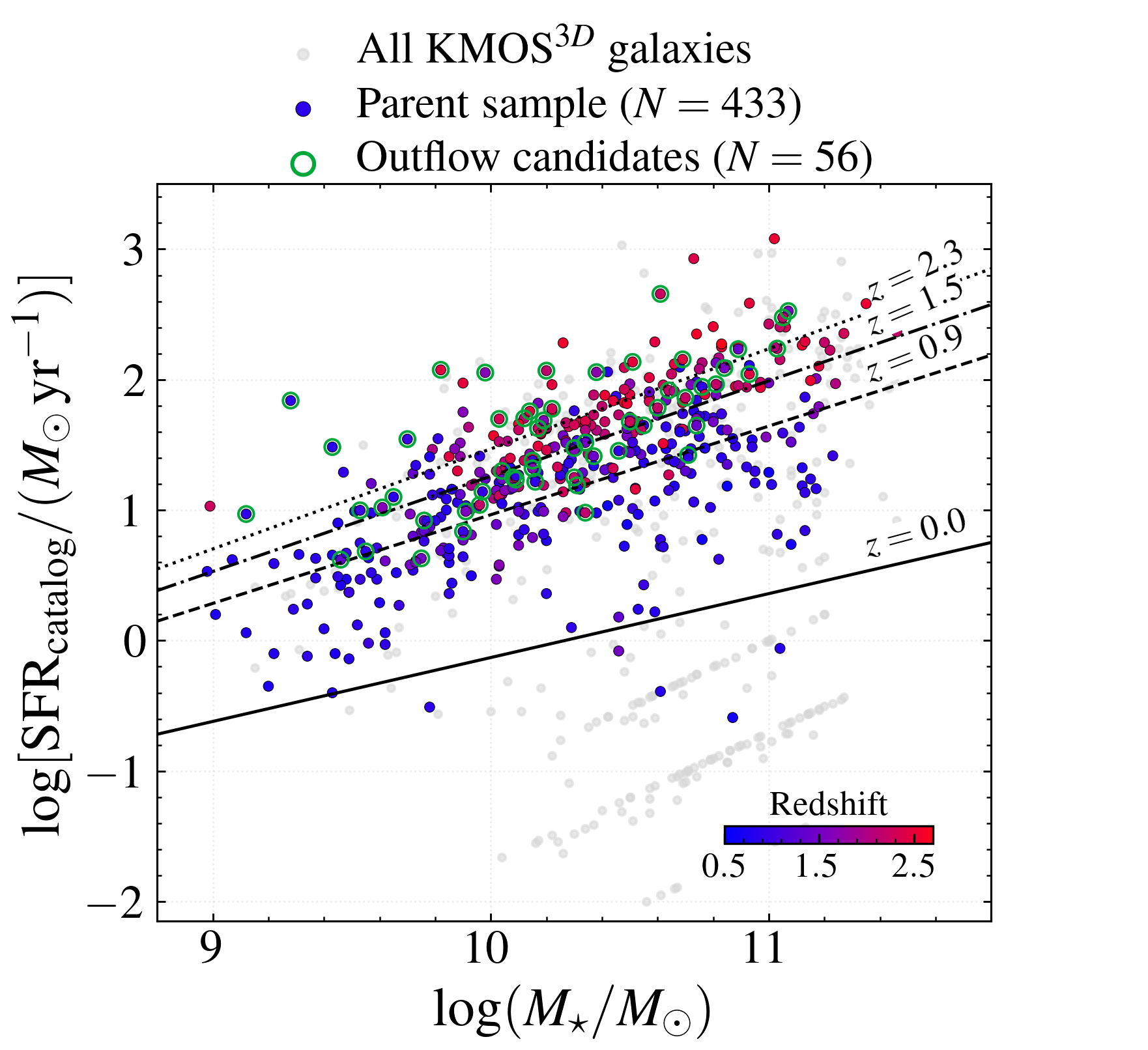}
    \caption{
    Stellar mass-SFR diagram of all 739 \kmos\ galaxies (gray). Colored circles represent 433 galaxies selected as the parent sample at the redshift designated by the color bar. Open green circles indicate samples with gas outflows (see Section~\ref{sec:spec_fitting}). The solid, dashed, dash-dotted, and dotted black lines show the main-sequence relation by \citet{Speagle_2014} at $z=0$, 0.9, 1.5, and 2.3, respectively.}
    \label{fig:samples}
    \end{figure}

Figure \ref{fig:samples} shows the distribution of our parent sample in the $M_\star-$SFR plane. The selected galaxies span $0.60<z<2.68$,
$8.98<\log(M_\star/M_\odot)<11.46$, and $0.26<{\rm SFR}<1.2\times10^3\,M_\odot\,{\rm yr}^{-1}$. 
At fixed stellar mass, galaxies in our parent sample at lower redshifts show lower SFR. They roughly lie along the main sequence at corresponding redshifts. %The outflow candidates are mostly those offset above their corresponding main sequence. 
%Table~\ref{tab:sample} lists the galaxy properties of all 329 tested galaxies, with the 56 outflow candidates identified in the final column.

We calculated the SFR surface density ($\Sigma_{\rm SFR}$) as
\begin{equation}
    \Sigma_{\rm SFR} =
    \frac{\mathrm{SFR}}
    {2\pi R_{\rm e,F160W}^{2}},
\end{equation}
where $\mathrm{SFR}$ and $R_{\rm e,F160W}$ are 
the SFR and the effective radius along the major axis in HST/F160W band from the final \kmos\ catalog \citep{Wisnioski_2019}. 
The factor of two corresponds to assuming that half
of the total SFR lies within the HST/F160W effective radius.
We adopted the HST/F160W radius because the HST images have a smaller point-spread function (PSF) FWHM of $\sim0.18$\signarcsec, compared with the typical KMOS seeing of $\sim0.5$\signarcsec.
The higher-resolution HST imaging provides a consistent size measurement across the sample. 
%The physical properties of samples are listed in Table ~\ref{tab:sample}.

%%% Move table 1 to Appendix

%We used the catalog SFRs and F160W radii consistently throughout our study.

\subsection{1D Spectral Extraction}
\label{sec:spec_extract}

We investigated ionized-gas outflows using the \ha\ emission.
A one-dimensional spectrum was constructed from each \kmos\ datacube by summing the flux within an aperture determined from the HST/F160W image in the 3D-HST archive\footnote{\url{https://archive.stsci.edu/prepds/3d-hst/}} \citep{Skelton_2014}. 
%Because the KMOS data are seeing-limited, we use higher-resolution HST/F160W imaging to determine the galaxy geometry used in the spectral extracting process.
%The HST/WFC3 F160W images were obtained from the 3D-HST archive\footnote{\url{https://archive.stsci.edu/prepds/3d-hst/}} \citep{Skelton_2014}. 
The HST images have a pixel scale of $0.06$\signarcsec\ and PSF FWHM of $\sim0.18$\signarcsec, providing a better resolution than the KMOS datacubes 
\citep{Skelton_2014,vanderWel_2012}. 
The \kmos\ catalog provides the F160W semi-major axis effective radius ($R_\mathrm{e,F160W}$) and axis ratio ($q$) obtained from the CANDELS catalog. 
These measurements were obtained by fitting a PSF-convolved S\'ersic profile to the HST images using GALFIT \citep{Peng_2010}. 
The position angle (PA), which is required to correctly orient the aperture for spectral extraction, was obtained by fitting PSF-convolved exponential profiles with fixed $R_\mathrm{e,F160W}$ and $q$ from the catalog to a 5\signarcsec$\times$5\signarcsec\ cutout centered at its catalog coordinates. 
The best-fitting PA was then
transformed into the KMOS pixel coordinate system and used, together
with the catalog $R_\mathrm{e,F160W}$ and $q$, to define the elliptical aperture for spectral extraction.
% We extracted one-dimensional spectra using an elliptical aperture based on their morphology from HST/WFC3 F160W images to trace the morphology of the stellar continuum. 

To account for the KMOS spatial resolution, the semi-major ($a_{\mathrm{ap}}$) and semi-minor ($b_\mathrm{ap}$) axes of the aperture are defined as 
\begin{equation}
a_{\mathrm{ap}} =
2.5\sqrt{R_\mathrm{e,F160W}^2+\sigma_\mathrm{PSF}^2},
\end{equation}
and
\begin{equation}
b_{\mathrm{ap}} =
2.5\sqrt{(qR_\mathrm{e,F160W})^2+\sigma_\mathrm{PSF}^2},
\end{equation}
where $\sigma_{\rm PSF}={\rm FWHM}_{\rm PSF}/2.355$ is calculated from the catalog PSF FWHM. 
The factor $2.5$ is to make the elliptical aperture enclose approximately 92\% of the total flux. This scale includes most of the expected emission, while limits the contribution of noise in the outer region.
% We centered each aperture on the sky coordinates provided by the catalog. These sky coordinates were converted to pixel coordinates using the WCS information in each KMOS datacube header.

Before summing the spectrum within the elliptical aperture to construct 1D integrated spectrum, we shifted the spectrum in each spaxel with an offset between the \ha\ centroid in each spaxel and the systemic velocity of the galaxy. This process can reduce the rotational broadening in the 1D spectrum \citep{Schreiber_2018,FS_2019}. 
The integrated \ha\ flux ($F_{\rm H\alpha}$) was then measured from the continuum-subtracted, velocity-shifted 1D spectrum by summing the flux density within $\pm500$ km s$^{-1}$ from the \ha\ systemic velocity.
The uncertainty of the integrated flux
was calculated by adding the variances in quadrature over the same velocity interval. 
We defined the integrated \ha\ signal-to-noise ratio (S/N) as the ratio of the integrated \ha\ flux to its uncertainty.
%, and the peak \ha\ S/N as the maximum flux-to-noise ratio of an individual channel within $\pm350$ km s$^{-1}$ of \ha.
Among 433 galaxies in the parent sample, 382 have an integrated H$\alpha$ S/N higher than $5$.%, to select galaxies

\subsection{Construction of the disk model in 1D spectrum}
\label{sec:kin_maps}

Several factors can artificially broaden the emission line detected in the 1D integrated spectrum obtained from the IFU, rather than showing the outflow's signature. 
In seeing-limited observations, the PSF spreads the light from each part of the galaxy over nearby spaxels, known as the beam smearing effect. In a rotating disk, line-of-sight velocities change as a function of distance from the center, so each spaxel contains a range of velocities. This effect is strongest near the galaxy center, where the velocity gradient is steepest. As a result, the emission line in each spaxel is broader than the intrinsic line width, in addition to the broadening by the instrumental line-spread function (LSF). The velocity shifting described in Section~\ref{sec:spec_extract} aligns the line centers of different spaxels but cannot remove this broadening within each spaxel. Thus the integrated spectrum still contain broad wings that can possibly mimic an outflow \citep{Davies_2019,FS_2019,Concas_2022}. For each galaxy, we constructed the line profile expected from beam smearing, rotation, and instrumental broadening, hereafter the disk model. Emission in excess of the disk model is fitted as an additional component that trace outflowing gas.

The disk model requires two ingredients for each galaxy: the spatial distribution of the \ha\ emission and the rotation of the disk. 
Both are measured from the \ha\ surface-brightness and velocity maps, respectively. 
To construct these maps, we fitted the \ha\ line in each spaxel with a single Gaussian plus a constant continuum, using inverse-variance-weighted nonlinear least squares (\texttt{scipy.optimize.curve\_fit}). Spaxels with (S/N)$_\mathrm{H\alpha}\geq5$ were fitted individually. For lower S/N spaxels, we fitted the mean spectrum of the surrounding $3\times3$ spaxels (0.6\signarcsec$\times$0.6\signarcsec). The fit was restricted to $\pm500$~km~s$^{-1}$ around \ha\ to avoid the adjacent \nii\ lines. 
In each spaxel, the \ha\ flux is the area under the fitted Gaussian profile, $F_{\rm H\alpha}=A_{\rm peak}\,\sigma_\lambda\sqrt{2\pi}$, where $A_{\rm peak}$ is the amplitude above the continuum and $\sigma_\lambda$ is the Gaussian standard deviation.  
From this surface-brightness map, we derived the effective radius ($R_e$), ellipticity, and position angle of the \ha\ emission (Section~\ref{sec:sb_profile}). 
The fitted line centroid gives the line-of-sight velocity. 
Section~\ref{sec:kinematics} describes how we derived the rotational velocity ($v_{\rm rot}$) and turnover radius ($r_t$) from the velocity map.

Spaxels without a valid velocity measurement were masked in the kinematic maps. We required at least ten valid positions in the velocity map for the kinematic fit (Section~\ref{sec:kinematics}). Among the 382 \ha-detected galaxies, 329 galaxies remain for further analysis. Table~\ref{tab:sample} lists their galaxy properties and adopted disk-model parameters.

\subsubsection{Surface-brightness profile}
\label{sec:sb_profile}
The surface-brightness profile describes how the \ha\ emission is distributed across the galaxy. We constructed the models with an exponential profile, equivalent to a S\'ersic profile with the S\'ersic index of $n=1$,
\begin{equation}
    I(R) = I_e \exp  \left( -1.678 \left[ \left( \frac{R}{R_e} \right) - 1 \right]\right), 
    \label{eq:sersic}
\end{equation}
where $R$ is the semi-major axis of the ellipse passing through each position, $I_e$ is the surface brightness at the effective radius, and $R_e$ is the semi-major axis half-light radius.
The models were then convolved with the empirical KMOS PSF, which is provided within the datacube before comparing with the the observed \ha\ surface-brightness map. 
The effective radius, ellipticity, position angle, total flux, and centroid offsets were free parameters in the fit.

\subsubsection{Rotating-disk kinematics}
\label{sec:kinematics}
We constructed the models of the line-of-sight velocity maps using an arc-tangent rotation curve \citep{Courteau_1997} as follows, 
\begin{equation}
    v_\mathrm{model}(r,\phi) = v_\mathrm{sys} + \frac{2}{\pi}v_\mathrm{rot}\arctan\left(\frac{r}{r_t}\right)\sin(i)\cos(\phi)
    \label{eq:v_model}
\end{equation}
where $v_\mathrm{sys}$ is the systemic velocity of the galaxy, $v_\mathrm{rot}$ is the asymptotic rotational velocity, $r_t$ is the turnover radius, and $i$ is the disk's inclination.
The disk-plane radius ($r$) and azimuthal angle ($\phi$) were calculated by rotating the sky coordinates ($x, y$) by the kinematic PA and deprojecting the minor-axis coordinate by $\cos(i)$.
The angle $\phi$ is measured in the disk plane relative to the kinematic major axis.
The inclination angles were determined from the catalog axis ratio, $\cos^2(i)\,=\,(q^2-q_0^2)/(1-q_0^2)$, by assuming an intrinsic thickness of $q_0=0.25$.
The inclination was fixed during the fitting.

Eq.~\ref{eq:v_model} was fitted to the observed velocity map to determine $v_{\rm rot}$, $r_t$, the kinematic PA, and center. 
However, the $v_{\rm rot}$ and $r_t$ obtained from this first fit are  affected by beam smearing.
We therefore use them as an initial guess when deriving the intrinsic values, as described in Section~\ref{sec:mock_cube}. 
Beam smearing flattens the observed velocity gradient but has little effect on the kinematic PA and center, so we kept them fixed afterwards. 

We assumed a spatially constant gas velocity dispersion, $\sigma_0$,
and adopted the redshift-dependent relation from \citet{Ubler_2019}:
\begin{equation}
\sigma_0\;[\rm km\;s^{-1}]=23.3+9.8\:z
\label{eq:sigma_0}
\end{equation}

We did not measure $\sigma_0$ from the observed dispersion maps, because dispersions measured from single-Gaussian fits might be partly inflated by the broad component in case a galaxy has an outflow.

\subsubsection{Construction of the mock cube}
\label{sec:mock_cube}

To find the intrinsic values of $v_{\rm rot}$ and $r_t$, the mock \ha\ datacubes $(x,y,\lambda)$ are constructed with $v_{\rm rot}$ and $r_t$ in the ranges of $v_{\rm rot}=60$--$600~{\rm km\,s^{-1}}$ and $r_t=0.05$--0.60\signarcsec, convolved with KMOS PSF, and fitted with the observed velocity map. The fitting process was performed using Levenberg-Marquardt algorithm in \texttt{scipy.optimize.curve\_fit}, by adopting the $v_{\rm rot}$ and $r_t$ from the previous section as initial guesses. 

For each set of $v_\mathrm{rot}$ and $r_t$, we generated a mock cube in which each spaxel contains a Gaussian line centered at the local
velocity predicted by Eq.~\ref{eq:v_model}.
The emission in each spaxel is weighted by the exponential surface brightness (Eq.~\ref{eq:sersic}).
We also included the disk components of \nii\ at the [N~\textsc{ii}] wavelengths, assuming the same spatial distribution and kinematics as \ha.

The modeled line width consists of the intrinsic velocity dispersion ($\sigma_0$) and the instrumental broadening ($\sigma_{\rm inst}$):
\begin{equation}
    \sigma_{\mathrm{model}}^2(\lambda)
    = \sigma_0^2+\sigma_{\mathrm{inst}}^2(\lambda)
    =
    \sigma_0^2+
    \left[\frac{c}{2.355\,R(\lambda)}\right]^2,
    \label{eq:local_line_width}
\end{equation}
where $R(\lambda)$ is the wavelength-dependent KMOS spectral resolution.
We assumed the same resolving power at the observed \ha\ centroid wavelength for the nearby \nii\ lines.

We convolved each wavelength slice of the mock cube with the KMOS PSF, approximated as a Gaussian with the catalog FWHM, to reproduce beam smearing. 
Modeled velocity maps are produced in the same manner as the observed ones (Section \ref{sec:kinematics}) and fitted with the observed velocity maps using the Levenberg-Marquardt algorithm. 
We then extracted the 1D integrated modeled spectrum from the best-fitted PSF-convolved mock cube using the same velocity-shifted method and aperture as the observed datacube.
We note that the model does not include additional turbulence or non-circular motions in the inner region of the galaxy. If this emission exists, it may be fitted as part of the broad component.

\begin{figure*}[t!]
    \centering
\includegraphics[
    width=\textwidth,
    height=0.72\textheight,
    keepaspectratio]{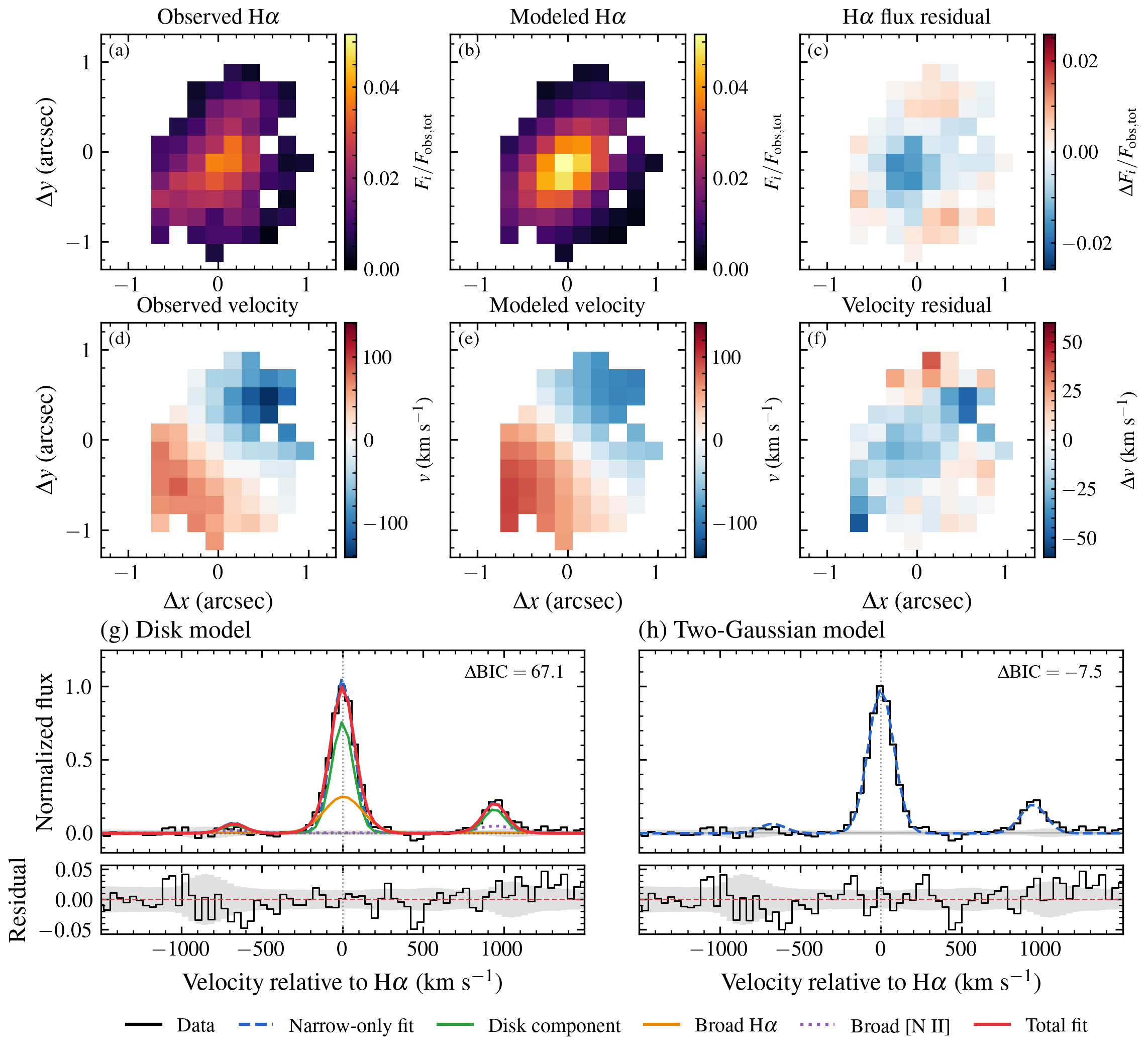}
    \caption{
    Example of the disk forward modeling and integrated spectral decomposition for COS4\_13701. The top-row panels show the observed H$\alpha$ surface-brightness distribution, the PSF-convolved exponential model, and their residual, respectively. Both maps and their residual are normalized by the same observed total flux. The middle-row panels show the observed line-of-sight velocity field, the PSF-convolved rotating-disk model, and their residual. The residual shows observed minus modeled velocity in km s$^{-1}$. The bottom panels show the same velocity-shifted spectrum fitted using our disk model in (g) and Gaussian profiles in (h), with the fit residuals below. The black histogram represents the observed spectrum, and the blue dashed line shows the best fit without a broad component in each panel. In (g), the green and orange curves show the disk and broad H$\alpha$ components of the joint fit, respectively. The purple dotted curve shows broad [N II], and the red curve shows the total model. In (h), the fit without a broad component is preferred. The gray region in each residual panel represents the $1\sigma$ spectral uncertainty.}
    \label{fig:forward_model_example}
\end{figure*}

Figure~\ref{fig:forward_model_example} shows an example of the disk modeling for COS4\_13701. 
The PSF-convolved model reproduces the overall \ha\ surface-brightness and velocity maps (panels a--f), indicating that the disk model provides a reliable prediction of the integrated line profile expected from rotation and beam smearing. 
The bottom panels compare two decompositions of the same velocity-shifted spectrum is the integrated spectrum, which uses two different methods in examining an outflow. 
The observed spectrum fits well with the combination of the disk model and a broad Gaussian component (panel g), indicating the outflow with $\sigma_{\rm broad}\approx114~{\rm km\,s^{-1}}$. 
COS4\_13701 is therefore identified as one of our outflow candidates.
For comparison, panel (h) shows the same spectrum fitted with a traditional narrow-plus-broad
Gaussian model. 
With a traditional narrow-plus-broad Gaussian fit (panel h), no broad component is required ($\Delta{\rm BIC}=-7.5$), because the single Gaussian broadens to $\sigma\approx72~{\rm km\,s^{-1}}$, wider than the disk model ($\sigma_{\rm disk}\approx57~{\rm km\,s^{-1}}$), and absorbs the wing emission.
This example shows that using the disk model from the kinematic maps can better identify broad component that a free Gaussian decomposition misses (Section~\ref{sec:beam_smearing}).

\subsection{Spectral Fitting and Outflow Analysis}
\label{sec:spec_fitting}
We search for outflow signature from broad residual emission using a physically motivated disk model rather than a traditional Gaussian profile to describe the disk kinematics.
We fit the velocity-shifted integrated spectra of 329 galaxies with 2 models: a disk model only and a disk+Gaussian models. The Gaussian profile in the latter model represents the broad emission from outflow, if it exists. 
The velocity offset of the disk is fixed at the value determined from the disk-only fit, while the amplitude of the disk model is allowed to vary.
%\textcolor{blue}{Both models include a linear continuum term to absorb any continuum remaining after the local continuum subtraction (Section~\ref{sec:spec_extract}) and use the same wavelength mask and noise weights.}

The fitting was performed in \ha\ and \nii\ emission lines simultaneously. 
The [N~\textsc{ii}] $\lambda6584$/\ha\ ratio is set as a free parameter,
while the [N~\textsc{ii}] $\lambda6584$/[N~\textsc{ii}] $\lambda6548$ ratio is fixed
to 3.07 \citep{Storey&Zeippen_2000}.
The broad-component kinematics are tied across all three lines.
When the narrow [N~\textsc{ii}]$\lambda6584$ line in the disk model has an amplitude-to-noise ratio less than 3 ($\mathrm{A/N}<3$) in the disk-only fit, its parameters cannot be constrained. In this case, we fit only \ha\ emission line in the wavelength range restricted to be within $\pm500$ km s$^{-1}$ of \ha\ to exclude the \nii\ lines in both the disk-only and disk+Gaussian fits .

A galaxy is classified as an outflow candidate if its spectrum satisfies all of the following criteria for having a statistically significant broad component.
\begin{enumerate}
    \item $\Delta{\rm BIC} = {\rm BIC}_{\rm disk} - {\rm BIC}_{\rm disk+Gaussian} \geq 10$
    \citep{Swinbank_2019,Avery_2021}. The BIC is the Bayesian Information Criterion defined as $BIC = \chi^2/s + k\ln(N/s)$ , where $k$ is the number of free parameters, $N$ is the number of wavelength channels used in the fit, and $s$ is the number of channels per instrumental resolution element.
    \item $A_{\rm broad}/\delta A_{\rm broad} \geq 3$, where $A_{\rm broad}$ is the H$\alpha$ amplitude of the broad Gaussian component and $\delta A_{\rm broad}$ is the standard deviation of the amplitudes recovered from 500 Monte Carlo refits of noise-perturbed spectra.
    \item $\sigma_{\mathrm{broad}}>\sigma_{\mathrm{disk}}$, where $\sigma_{\mathrm{disk}}$ is the LSF-corrected velocity dispersion of the disk model.
\end{enumerate}
Among the 329 galaxies, 56 galaxies ($\sim 17.0\%$) satisfied all the selection criteria for having broad components, without poorly constrained or ambiguous spectral fits. These galaxies are regarded as outflow candidates.
We further examined whether our outflow selection is sensitive to intrinsic dispersion $\sigma_0$, where we fixed as constant in Section~\ref{sec:kin_maps}.
We repeated the candidate selection in 100 Monte Carlo realizations.
Each realization, we random $\sigma_0$ from the Gaussian-noise added \citet{Ubler_2019} relation, with a standard deviation of 10~km\,s$^{-1}$.
A median of 82\% of the candidates are retained. 
The candidates that drop out are mainly weak detections with the median $\Delta{\rm BIC}=26$, compared with $\Delta{\rm BIC}=132$ for the robust candidates. 

\begin{deluxetable*}{lcccccccccccccc}
\tabletypesize{\scriptsize}
\setlength{\tabcolsep}{2pt}
\tablewidth{\textwidth}
\tablecaption{Identification, host-galaxy properties, and disk-model parameters of the 329
galaxies tested for broad H$\alpha$ emission.\label{tab:sample}}
\tablehead{
\colhead{Target} & \colhead{R.A.} & \colhead{Decl.} & \colhead{$z$} & \colhead{$m_{\rm F160W}$} &
\colhead{$\log M_\star$} & \colhead{SFR} & \colhead{$R_{\rm e,F160W}$} & \colhead{$i$} &
\colhead{$v_{\rm rot}$} & \colhead{$r_t$} & \colhead{$\sigma_0$} & \colhead{$A_{\rm H\alpha}$} &
\colhead{S/N} & \colhead{Outflow} \\
\colhead{} & \colhead{(J2000)} & \colhead{(J2000)} & \colhead{} & \colhead{(AB)} & \colhead{($M_\odot$)} &
\colhead{($M_\odot\,{\rm yr^{-1}}$)} & \colhead{(kpc)} & \colhead{(deg)} & \colhead{(km\,s$^{-1}$)} &
\colhead{(kpc)} & \colhead{(km\,s$^{-1}$)} & \colhead{(mag)} & \colhead{(H$\alpha$)} & \colhead{candidate}}
\startdata
COS4\_01351$^{\rm e}$ & 10:00:34.23 & +02:11:49.1 & 0.8535 & 20.31 & 10.73 & 57.4 & 8.58 & 87 & 520 & 4.60 & 32 & 2.36 & 23.0 & N \\
COS4\_01670 & 10:00:32.56 & +02:11:57.9 & 0.9270 & 20.61 & 10.52 & 28.8 & 3.54 & 32 & 205 & 0.59 & 32 & 1.46 & 8.9 & N \\
COS4\_02167 & 10:00:22.14 & +02:12:16.0 & 0.8271 & 20.16 & 10.58 & 29.3 & 7.38 & 44 & 135 & 4.52 & 31 & 1.46 & 13.1 & N \\
COS4\_02418 & 10:00:37.31 & +02:12:19.6 & 0.7770 & 20.49 & 10.35 & 35.0 & 2.86 & 47 & 275 & 0.43 & 31 & 2.60 & 9.8 & N \\
COS4\_02567 & 10:00:26.47 & +02:12:27.4 & 0.9244 & 20.87 & 10.72 & 29.5 & 5.03 & 65 & 390 & 1.80 & 32 & 1.59 & 11.7 & N \\
COS4\_02672 & 10:00:31.07 & +02:12:25.9 & 2.3075 & 22.24 & 10.57 & 72.8 & 4.12 & 64 & 185 & 0.95 & 46 & 1.04 & 28.6 & N \\
COS4\_03179 & 10:00:40.34 & +02:12:40.7 & 2.1707 & 23.26 & 10.02 & 12.6 & 2.45 & 40 & 350 & 0.58 & 45 & 0.90 & 26.1 & N \\
COS4\_03324 & 10:00:35.62 & +02:12:47.3 & 2.3068 & 22.44 & 10.62 & 91.0 & 4.71 & 49 & 125 & 4.88 & 46 & 1.46 & 21.6 & N \\
COS4\_03493$^{\rm e}$ & 10:00:41.73 & +02:12:57.1 & 0.6790 & 20.30 & 10.49 & 7.8 & 3.92 & 69 & 60 & 4.23 & 30 & 1.32 & 8.1 & N \\
COS4\_03784 & 10:00:28.41 & +02:13:00.2 & 1.5043 & 22.33 & 10.26 & 37.2 & 2.54 & 53 & 545 & 2.22 & 38 & 1.72 & 20.0 & N \\
COS4\_03814$^{\rm e}$ & 10:00:48.12 & +02:13:05.9 & 0.8793 & 20.50 & 10.70 & 40.5 & 2.53 & 53 & 340 & 0.39 & 32 & 1.18 & 21.9 & N \\
COS4\_04453$^{\rm e}$ & 10:00:30.50 & +02:13:23.7 & 2.4380 & 22.80 & 10.50 & 76.8 & 3.02 & 64 & 140 & 0.41 & 47 & 1.32 & 21.9 & N \\
COS4\_04519 & 10:00:28.64 & +02:13:27.0 & 2.2285 & 22.44 & 10.61 & 453.8 & 2.38 & 54 & 240 & 1.24 & 45 & 1.59 & 33.2 & Y \\
COS4\_04669$^{\rm e}$ & 10:00:17.64 & +02:13:35.0 & 1.0317 & 20.45 & 10.80 & 51.0 & 6.39 & 52 & 240 & 0.40 & 33 & 1.85 & 25.5 & N \\
COS4\_04930 & 10:00:29.04 & +02:13:43.7 & 2.2271 & 22.65 & 10.51 & 38.9 & 3.79 & 64 & 310 & 2.86 & 45 & 1.46 & 17.8 & N \\
\enddata
\tablecomments{Table~\ref{tab:sample} is published in its entirety in machine-readable format;
the first 15 rows are shown here for guidance. Coordinates,
redshifts, stellar masses, and SFRs are from the KMOS$^{\rm 3D}$ catalog
\citep{Wisnioski_2019}; $m_{\rm F160W}$ is the total 3D-HST v4.1 magnitude \citep{Skelton_2014}.
$i$ is derived from the catalog axis ratio assuming $q_0=0.25$. $v_{\rm rot}$ and $r_t$ are the best-fitting disk-model parameters (Section~\ref{sec:kin_maps}) and $\sigma_0$ is the adopted intrinsic
dispersion \citep{Ubler_2019}. $A_{\rm H\alpha}$ is the nebular attenuation (Eq.~\ref{eq:dust}). S/N is the
integrated H$\alpha$ signal-to-noise ratio (Section~3.2).
$^{\rm e}$Disk rotation parameter at the edge of the model grid ($r_t=0\farcs05$ or $0\farcs60$, or
$v_{\rm rot}=60$ or $600\,{\rm km\,s^{-1}}$); the turnover is not resolved and $v_{\rm rot}$ and
$r_t$ are individually poorly constrained. U3\_10584 has no 3D-HST F160W counterpart.}
\end{deluxetable*}

% \subsection{Outflow Incidence}
% \label{sec:incidence}

% We compute the outflow detection fraction as a function of $M_\star$, SFR, \sfrsd, and integrated (S/N)$_{\rm H\alpha}$ as shown in Figure~\ref{fig:incidence}.
% The detection fraction increases strongly with \ha\ S/N. No outflows were detected among the 83 galaxies in the lowest-S/N quartile, whereas 44 of 82 (54\%) were identified as outflow candidates in the highest-S/N quartile. The detection fraction also increases with \sfrsd, while it shows no obvious trend with stellar mass and only a weak increase in the highest SFR bin. 
% This shows that the compactness of the star-forming region and sensitivity of the \ha\ emission line both play a role in the detection of the broad component.
% We find no significant dependence on disk inclination.

\subsection{Outflow velocity}
\label{sec:velocity}

We estimated the maximum outflow velocity following the definition by \cite{Rupke_2013}:
\begin{equation}
     v_\mathrm{max}=|v_\mathrm{broad}-v_\mathrm{disk}|+2\,\sigma_\mathrm{broad},
     \label{eq:v_max}
\end{equation}
where $v_\mathrm{broad}$ and $v_\mathrm{disk}$ are the centroid velocities of the broad and disk components relative to the \ha\ systemic velocity, and $\sigma_\mathrm{broad}$ is the velocity dispersion of the broad component after correcting for the instrumental LSF ($\sigma_\mathrm{broad}=\sqrt{\sigma^2_\mathrm{obs}-\sigma^2_\mathrm{LSF}}$).

The resulting maximum velocities of all 56 outflow candidates range from
$158$ to $582\ \mathrm{km\,s^{-1}}$, with a median of
$283\ \mathrm{km\,s^{-1}}$.
The maximum velocity is dominated by the high velocity dispersion ($\sigma_\mathrm{broad,med}\sim134$ km s$^{-1}$) rather than the absolute velocity offset (median $|v_\mathrm{broad}-v_\mathrm{disk}|\;\sim13$ km s$^{-1}$).
Table~\ref{tab:outflow_properties} lists the measured velocities, together with the broad-component centroid relative to the disk, i.e.,  $\Delta v_{\rm broad}=v_{\rm broad}-v_{\rm disk}$. The broad components are preferentially blueshifted (29 blueshifted and 13 redshifted; the remaining 14 are consistent with zero). 
We tested whether a preferential blueshift arises because the disk obscures part of the  receding side of the outflow.
We found no significant correlation between $\Delta v_{\rm broad}$ and disk inclination (Spearman's rank correlation coefficient $\rho=-0.13$, with $p=0.34$).
The absence of an inclination trend may be due to the small number of nearly face-on candidates, which are expected to see outflows more directly in case of bi-conical outflow structure. This suggests that outflows have wide-opening angle, consistent with other high-$z$ studies \citep{Swinbank_2019,FS_2019}.

\subsection{Mass outflow rates}
\label{sec:mass-outflow-rates}

We estimate the mass outflow rate of the ionized gas as
\begin{equation}
\dot{M}_{\rm out} = M_{\rm out}\,\frac{v_{\rm out}}{R_{\rm out}},
\label{eq:mdot}
\end{equation}
where $M_{\rm out}$ is the ionized gas mass in the outflow. Because the outflows are usually spatially unresolved, we adopted $v_{\rm out}=v_{\rm max}$ and $R_{\rm out}=R_{\rm e,F160W}$.
This expression gives the time-averaged rate at which the outflowing gas crosses $R_{\rm out}$ \citep{Genzel_2011,Newman_2012,Weldon_2024}.

The ionized gas mass is derived from the extinction-corrected luminosity of the broad \ha\ component, $L_{\rm H\alpha,br}^{\rm corr}$, 
\begin{equation}
M_{\rm out}= \frac{1.36\,m_{\rm H}}
{\gamma_{\rm H\alpha}(T_e)n_e}
L_{\rm H\alpha,br}^{\rm corr}
\label{eq:mout}
\end{equation}
where $m_{\rm H}$ is the hydrogen atomic mass, $n_e$ is the electron number density of the outflowing gas, and the factor 1.36 accounts for helium. We assumed Case B recombination at $T_e=10^4$ K, for which $\gamma_{\rm H\alpha}=3.56\times10^{-25}~{\rm erg\,cm^{3}\,s^{-1}}$ \citep{Ostebrock_2006}. 

The extinction-corrected  luminosity is 
\begin{equation}
    L_{\rm H\alpha,broad}^{\rm corr}
    =4\pi D_L^2 F_{\rm H\alpha,broad}
    10^{0.4A_{\rm H\alpha}},
\end{equation}
where $D_L$ is the luminosity distance and $F_{\rm H\alpha,broad}$ is the observed flux of the broad component. 
We derived the nebular attenuation from the stellar continuum extinction $A_V$ in the \kmos catalog, following \citet{Wuyts_2013}, 
\begin{equation}
    A_{\rm H\alpha}
    = 1.9A_{\rm cont}-0.15A_{\rm cont}^{2},
\label{eq:dust}
\end{equation}
where $A_{\rm cont}=0.82A_V$ is the continuum attenuation at the
wavelength of \ha\ emission. 
This prescription accounts for the
additional attenuation of nebular emission relative to
the stellar continuum.

    \begin{figure*}[t!]
    \centering
    \includegraphics[width=0.9\textwidth]{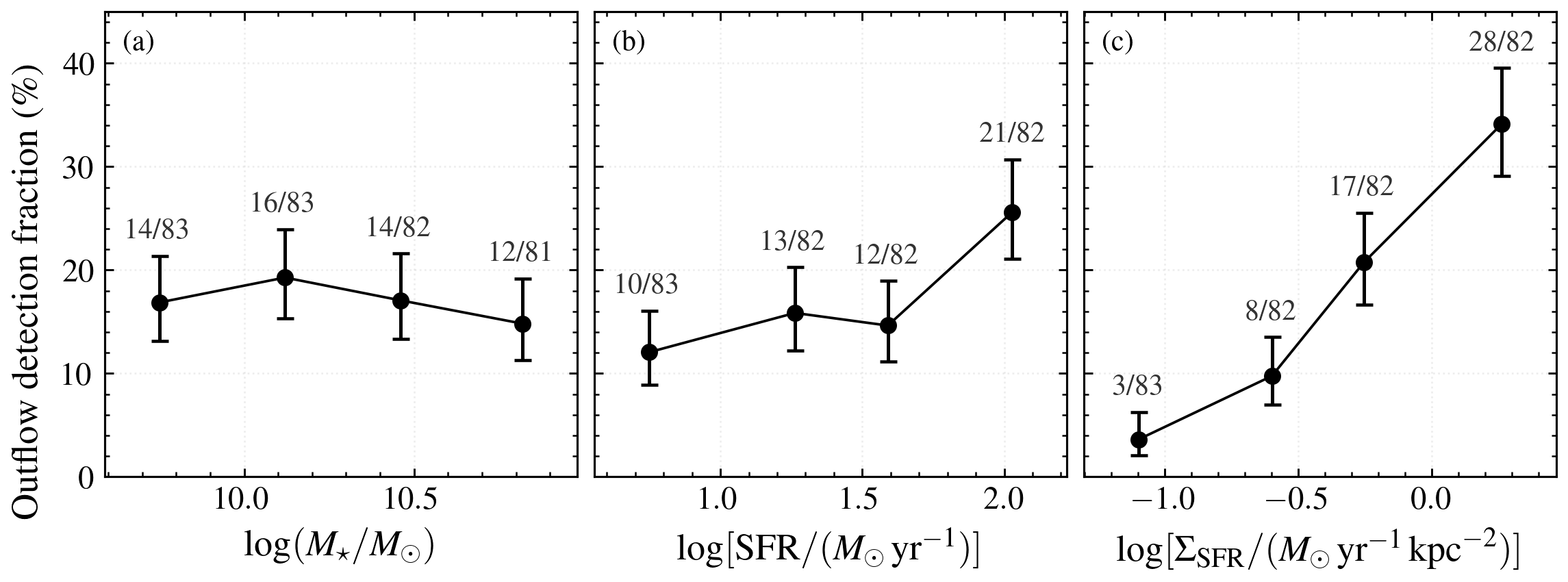}
    \caption{Outflow detection fraction as a function of (a) stellar mass, (b) star formation rate (SFR), and (c) SFR surface density. In each bin, the incidence is calculated as $N_{\rm out}/N_{\rm gal}$, where $N_{\rm out}$ is the number of broad H$\alpha$ outflow detections. Both numbers are illustrated for each bin above the data points. Error bars show the $1\sigma$ binomial confidence intervals.}
    \label{fig:incidence}
    \end{figure*}
    
The electron number density can be derived from [S\,\textsc{ii}]$\lambda\lambda6716,6731$ emission lines. 
However, they are generally too faint in individual spectra. 
We stacked 55 of the 56 outflow candidates with available [S\,\textsc{ii}] coverage. GS4\_33234 was excluded because its spectrum does not cover the [S\,\textsc{ii}] doublet.
The spectra were shifted to the disk rest frame and normalized by their H$\alpha$ peaks before stacking. 
We fitted disk model and broad components to both [S\,\textsc{ii}] lines. The centroid and velocity dispersion of the broad [S\,\textsc{ii}] component were tied to those of broad \ha.
The broad-component ratio is [S\,{\sc ii}]\,$\lambda6716$/[S\,{\sc ii}]\,$\lambda6731=1.24^{+0.07}_{-0.07}$, 
which corresponds to $n_{e,\rm br}=164^{+70}_{-61}~{\rm cm^{-3}}$ at $T_e=10^4$ K, using the conversion of \citet{Sanders_2016}, with $1\sigma$ uncertainties from 500 Monte Carlo realizations. We adopt the broad-component density for all candidates.

\newsavebox{\TableTwoBody}
\begin{table*}[tp]
\centering
\caption{Host-galaxy and ionized-outflow properties of the 56 outflow candidates.}
\label{tab:outflow_properties}
\begingroup
\scriptsize
\setlength{\tabcolsep}{5.8pt}
\renewcommand{\arraystretch}{0.90}
% AASTeX 6.3's column-number scan inserts space before a boxed tabular.
% This table does not use automatic column numbers.
\ifdefined\countcols\def\countcols#1\relax{}\fi
\begin{lrbox}{\TableTwoBody}
\begin{tabular}{@{}lcccccccccc@{}}
\hline\hline
Target & $z$ & $\log M_\star$ & SFR & $\log\Sigma_{\rm SFR}$ &
$R_{\rm out}$ & $v_{\rm max}$ & $\Delta v_{\rm broad}$ &
$\log L^{\rm corr}_{\rm H\alpha,br}$ & $\log\dot{M}_{\rm out}$ & $\log\eta$ \\
 & & ($M_\odot$) & ($M_\odot\,{\rm yr^{-1}}$) &
($M_\odot\,{\rm yr^{-1}\,kpc^{-2}}$) & (kpc) & (km\,s$^{-1}$) &
(km\,s$^{-1}$) & (erg\,s$^{-1}$) & ($M_\odot\,{\rm yr^{-1}}$) & \\
\hline
COS4\_04519 & 2.2285 & 10.61 & 453.8 & 1.10 & 2.38 & $235^{+21}_{-14}$ & $-5^{+2}_{-2}$ & $43.18\pm0.04$ & $1.48\pm0.05$ & $-1.18\pm0.05$ \\
COS4\_06750 & 2.1270 & 10.12 & 50.5 & -0.04 & 2.98 & $367^{+45}_{-43}$ & $-16^{+10}_{-13}$ & $42.42\pm0.04$ & $0.81\pm0.07$ & $-0.89\pm0.07$ \\
COS4\_09156 & 0.9384 & 9.97 & 13.8 & -0.09 & 1.64 & $287^{+65}_{-33}$ & $-10^{+8}_{-16}$ & $42.41\pm0.06$ & $0.95\pm0.09$ & $-0.19\pm0.09$ \\
COS4\_10048 & 1.4968 & 10.34 & 32.9 & -1.24 & 9.54 & $370^{+127}_{-52}$ & $-44^{+13}_{-10}$ & $42.44\pm0.06$ & $0.33\pm0.12$ & $-1.19\pm0.12$ \\
COS4\_10060 & 1.5136 & 9.76 & 8.3 & -0.75 & 2.73 & $185^{+23}_{-18}$ & $-27^{+20}_{-9}$ & $41.99\pm0.10$ & $0.13\pm0.11$ & $-0.79\pm0.11$ \\
COS4\_13038 & 1.4981 & 10.31 & 15.5 & -0.55 & 2.95 & $358^{+55}_{-69}$ & $11^{+20}_{-16}$ & $42.03\pm0.05$ & $0.42\pm0.09$ & $-0.77\pm0.09$ \\
COS4\_13174 & 2.0971 & 11.03 & 172.9 & -0.15 & 6.27 & $508^{+75}_{-48}$ & $16^{+19}_{-19}$ & $43.06\pm0.06$ & $1.27\pm0.08$ & $-0.97\pm0.08$ \\
COS4\_13701 & 2.1664 & 10.64 & 82.7 & -0.08 & 3.99 & $233^{+28}_{-25}$ & $5^{+3}_{-3}$ & $42.89\pm0.06$ & $0.96\pm0.08$ & $-0.96\pm0.08$ \\
COS4\_14400 & 0.8994 & 10.30 & 29.9 & -0.25 & 2.91 & $229^{+14}_{-14}$ & $2^{+2}_{-2}$ & $42.82\pm0.05$ & $1.02\pm0.06$ & $-0.46\pm0.06$ \\
COS4\_16986 & 0.9057 & 9.12 & 9.3 & 0.44 & 0.73 & $187^{+11}_{-9}$ & $14^{+2}_{-1}$ & $41.98\pm0.02$ & $0.69\pm0.04$ & $-0.28\pm0.04$ \\
COS4\_17162 & 1.6552 & 9.98 & 113.2 & 0.70 & 1.91 & $293^{+9}_{-9}$ & $-41^{+3}_{-3}$ & $42.81\pm0.02$ & $1.30\pm0.03$ & $-0.76\pm0.03$ \\
COS4\_17519 & 1.7078 & 10.38 & 114.1 & 0.22 & 3.32 & $410^{+21}_{-22}$ & $53^{+7}_{-7}$ & $42.98\pm0.02$ & $1.38\pm0.03$ & $-0.68\pm0.03$ \\
COS4\_18358 & 1.6485 & 9.61 & 10.5 & -0.46 & 2.19 & $263^{+26}_{-25}$ & $-39^{+7}_{-8}$ & $41.74\pm0.07$ & $0.12\pm0.08$ & $-0.90\pm0.08$ \\
COS4\_18435 & 1.4295 & 10.37 & 25.9 & -0.25 & 2.72 & $230^{+17}_{-11}$ & $5^{+1}_{-1}$ & $42.52\pm0.11$ & $0.75\pm0.11$ & $-0.67\pm0.11$ \\
COS4\_19667 & 0.8912 & 10.16 & 16.5 & -0.51 & 2.93 & $277^{+43}_{-45}$ & $22^{+10}_{-8}$ & $42.16\pm0.07$ & $0.44\pm0.10$ & $-0.78\pm0.10$ \\
COS4\_19753 & 2.4689 & 10.51 & 136.5 & 0.12 & 4.06 & $243^{+28}_{-27}$ & $-10^{+5}_{-9}$ & $43.14\pm0.06$ & $1.21\pm0.08$ & $-0.92\pm0.08$ \\
COS4\_19780 & 0.8893 & 9.28 & 69.1 & 0.04 & 3.17 & $244^{+17}_{-18}$ & $-13^{+4}_{-4}$ & $42.16\pm0.05$ & $0.35\pm0.06$ & $-1.49\pm0.06$ \\
COS4\_20595 & 1.6547 & 10.08 & 17.8 & -0.34 & 2.48 & $219^{+19}_{-16}$ & $-12^{+2}_{-2}$ & $42.31\pm0.05$ & $0.55\pm0.06$ & $-0.70\pm0.06$ \\
COS4\_20618 & 0.9017 & 10.46 & 28.4 & -0.62 & 4.33 & $225^{+26}_{-18}$ & $2^{+3}_{-3}$ & $41.94\pm0.08$ & $-0.04\pm0.10$ & $-1.50\pm0.10$ \\
COS4\_21570 & 2.1713 & 10.30 & 17.8 & -0.24 & 2.22 & $281^{+13}_{-13}$ & $-11^{+3}_{-4}$ & $42.48\pm0.02$ & $0.88\pm0.03$ & $-0.37\pm0.03$ \\
COS4\_22100 & 0.8927 & 10.71 & 26.4 & -1.19 & 8.05 & $426^{+34}_{-34}$ & $101^{+104}_{-19}$ & $41.74\pm0.15$ & $-0.23\pm0.16$ & $-1.65\pm0.16$ \\
COS4\_23070 & 0.8369 & 9.43 & 30.4 & 0.07 & 2.02 & $285^{+11}_{-12}$ & $-4^{+3}_{-4}$ & $42.21\pm0.02$ & $0.66\pm0.03$ & $-0.82\pm0.03$ \\
COS4\_25229 & 2.1808 & 10.04 & 20.0 & 0.33 & 1.23 & $191^{+20}_{-15}$ & $3^{+2}_{-1}$ & $42.56\pm0.07$ & $1.05\pm0.08$ & $-0.25\pm0.08$ \\
GS4\_01962 & 1.3424 & 9.46 & 4.2 & -0.54 & 1.51 & $204^{+24}_{-18}$ & $2^{+4}_{-3}$ & $41.82\pm0.05$ & $0.25\pm0.07$ & $-0.37\pm0.07$ \\
GS4\_03943 & 0.9766 & 10.09 & 17.1 & 0.15 & 1.39 & $158^{+22}_{-16}$ & $-12^{+4}_{-5}$ & $42.35\pm0.11$ & $0.70\pm0.12$ & $-0.53\pm0.12$ \\
GS4\_09989 & 0.8319 & 9.65 & 12.6 & -0.41 & 2.28 & $338^{+33}_{-29}$ & $-17^{+12}_{-13}$ & $41.76\pm0.05$ & $0.23\pm0.06$ & $-0.87\pm0.06$ \\
GS4\_10566 & 0.9965 & 9.90 & 6.8 & -0.36 & 1.58 & $241^{+23}_{-20}$ & $-13^{+3}_{-3}$ & $41.42\pm0.05$ & $-0.10\pm0.06$ & $-0.93\pm0.06$ \\
GS4\_13126 & 0.9899 & 9.70 & 35.0 & 0.08 & 2.14 & $435^{+33}_{-26}$ & $-15^{+11}_{-9}$ & $42.62\pm0.05$ & $1.23\pm0.06$ & $-0.32\pm0.06$ \\
GS4\_33234 & 1.0394 & 10.15 & 24.0 & -0.16 & 2.33 & $556^{+137}_{-120}$ & $87^{+37}_{-36}$ & $42.18\pm0.06$ & $0.86\pm0.12$ & $-0.52\pm0.12$ \\
GS4\_36094 & 0.8928 & 10.55 & 44.5 & 0.26 & 1.97 & $240^{+12}_{-13}$ & $-39^{+5}_{-5}$ & $42.03\pm0.05$ & $0.41\pm0.06$ & $-1.24\pm0.06$ \\
GS4\_37745 & 2.4311 & 10.93 & 110.2 & 1.63 & 0.64 & $323^{+19}_{-14}$ & $-8^{+4}_{-5}$ & $42.55\pm0.04$ & $1.56\pm0.05$ & $-0.49\pm0.05$ \\
GS4\_38116 & 2.1965 & 10.17 & 42.4 & 0.43 & 1.58 & $269^{+45}_{-26}$ & $6^{+10}_{-5}$ & $42.62\pm0.09$ & $1.15\pm0.11$ & $-0.47\pm0.11$ \\
GS4\_40679 & 2.4080 & 10.69 & 142.9 & 0.15 & 4.03 & $353^{+56}_{-48}$ & $-38^{+15}_{-18}$ & $42.66\pm0.06$ & $0.91\pm0.09$ & $-1.25\pm0.09$ \\
GS4\_40768$^{\rm A}$ & 2.3033 & 10.22 & 59.8 & -0.07 & 3.34 & $247^{+12}_{-12}$ & $7^{+2}_{-2}$ & $43.20\pm0.02$ & $1.37\pm0.03$ & $-0.40\pm0.03$ \\
GS4\_42235 & 2.4325 & 10.14 & 57.1 & -0.02 & 3.07 & $338^{+31}_{-26}$ & $-16^{+8}_{-11}$ & $42.82\pm0.06$ & $1.17\pm0.07$ & $-0.59\pm0.07$ \\
GS4\_42363 & 2.1408 & 10.20 & 117.1 & 0.64 & 2.06 & $242^{+23}_{-22}$ & $-12^{+4}_{-6}$ & $42.52\pm0.04$ & $0.89\pm0.06$ & $-1.18\pm0.06$ \\
GS4\_44848 & 1.5498 & 10.84 & 122.7 & -0.02 & 4.52 & $582^{+178}_{-108}$ & $29^{+72}_{-34}$ & $42.51\pm0.06$ & $0.92\pm0.12$ & $-1.17\pm0.12$ \\
GS4\_46432 & 2.4353 & 9.82 & 118.8 & 0.50 & 2.44 & $336^{+54}_{-37}$ & $17^{+12}_{-9}$ & $42.74\pm0.04$ & $1.18\pm0.07$ & $-0.89\pm0.07$ \\
GS4\_46938 & 2.3323 & 10.03 & 49.9 & 0.75 & 1.19 & $349^{+30}_{-30}$ & $4^{+8}_{-6}$ & $42.80\pm0.03$ & $1.57\pm0.05$ & $-0.13\pm0.05$ \\
U4\_11582 & 2.1845 & 10.81 & 92.1 & 0.29 & 2.73 & $303^{+52}_{-42}$ & $-12^{+12}_{-15}$ & $42.65\pm0.07$ & $0.99\pm0.12$ & $-0.97\pm0.12$ \\
U4\_14602 & 2.1604 & 10.34 & 9.5 & 0.05 & 1.17 & $255^{+31}_{-21}$ & $-2^{+3}_{-8}$ & $42.54\pm0.03$ & $1.18\pm0.06$ & $0.20\pm0.06$ \\
U4\_19754 & 1.4625 & 9.75 & 4.3 & -1.09 & 2.88 & $236^{+12}_{-12}$ & $-11^{+2}_{-3}$ & $42.02\pm0.03$ & $0.24\pm0.04$ & $-0.39\pm0.04$ \\
U4\_20547 & 2.1893 & 10.60 & 60.8 & 0.12 & 2.70 & $232^{+36}_{-19}$ & $-0^{+3}_{-2}$ & $42.79\pm0.09$ & $1.03\pm0.10$ & $-0.76\pm0.10$ \\
U4\_22575 & 1.6509 & 10.15 & 20.9 & 0.12 & 1.59 & $311^{+46}_{-35}$ & $-19^{+9}_{-11}$ & $42.07\pm0.03$ & $0.66\pm0.07$ & $-0.66\pm0.07$ \\
U4\_23534 & 0.9206 & 10.76 & 88.0 & 0.36 & 2.47 & $313^{+174}_{-47}$ & $3^{+9}_{-10}$ & $42.29\pm0.08$ & $0.69\pm0.18$ & $-1.25\pm0.18$ \\
U4\_24247 & 2.1905 & 10.70 & 72.7 & -0.25 & 4.53 & $279^{+15}_{-17}$ & $3^{+3}_{-3}$ & $43.04\pm0.02$ & $1.14\pm0.04$ & $-0.73\pm0.04$ \\
U4\_26264 & 2.1761 & 9.96 & 11.0 & -0.03 & 1.37 & $535^{+131}_{-92}$ & $-15^{+37}_{-60}$ & $42.13\pm0.08$ & $1.02\pm0.12$ & $-0.02\pm0.12$ \\
U4\_27928 & 1.4193 & 10.74 & 44.4 & -0.38 & 4.14 & $581^{+110}_{-80}$ & $-17^{+27}_{-40}$ & $42.40\pm0.07$ & $0.85\pm0.10$ & $-0.80\pm0.10$ \\
U4\_28931 & 1.5999 & 9.91 & 9.8 & -0.73 & 2.89 & $222^{+20}_{-20}$ & $31^{+7}_{-6}$ & $42.58\pm0.04$ & $0.77\pm0.06$ & $-0.22\pm0.06$ \\
U4\_31577 & 1.5175 & 11.07 & 335.2 & 0.44 & 4.39 & $385^{+23}_{-23}$ & $-9^{+3}_{-3}$ & $42.80\pm0.02$ & $1.04\pm0.03$ & $-1.48\pm0.03$ \\
U4\_32570 & 1.4183 & 10.89 & 171.3 & -0.15 & 6.19 & $533^{+20}_{-20}$ & $-20^{+6}_{-6}$ & $42.79\pm0.02$ & $1.03\pm0.02$ & $-1.20\pm0.02$ \\
U4\_34480 & 1.6499 & 10.19 & 48.6 & -0.39 & 4.35 & $312^{+43}_{-63}$ & $-62^{+24}_{-18}$ & $42.06\pm0.06$ & $0.22\pm0.10$ & $-1.47\pm0.10$ \\
U4\_34545 & 1.0100 & 9.53 & 10.0 & -0.66 & 2.69 & $185^{+27}_{-24}$ & $-10^{+4}_{-7}$ & $41.82\pm0.08$ & $-0.04\pm0.10$ & $-1.04\pm0.10$ \\
U4\_36568 & 2.1772 & 11.05 & 299.5 & 0.64 & 3.30 & $371^{+25}_{-27}$ & $24^{+6}_{-6}$ & $43.12\pm0.05$ & $1.47\pm0.06$ & $-1.00\pm0.06$ \\
U4\_36677 & 2.2489 & 10.50 & 47.7 & 0.49 & 1.56 & $321^{+16}_{-19}$ & $-22^{+3}_{-3}$ & $42.93\pm0.03$ & $1.55\pm0.04$ & $-0.13\pm0.04$ \\
U4\_37219 & 0.8785 & 9.55 & 4.8 & -0.40 & 1.38 & $217^{+23}_{-21}$ & $-9^{+5}_{-5}$ & $41.98\pm0.07$ & $0.48\pm0.08$ & $-0.21\pm0.08$ \\
\hline
\end{tabular}
\end{lrbox}
\par\noindent\makebox[\textwidth][c]{\scalebox{0.98}{\usebox{\TableTwoBody}}}\par\smallskip
\noindent
\begin{minipage}{\textwidth}
\textit{Note.} $\Sigma_{\rm SFR}={\rm SFR}/(2\pi R_{\rm e,F160W}^2)$
and $R_{\rm out}=R_{\rm e,F160W}$. $v_{\rm max}=|v_{\rm broad}-v_{\rm disk}|+2\sigma_{\rm broad}$
(Eq.~8). $\Delta v_{\rm broad}=v_{\rm broad}-v_{\rm disk}$ is the broad-component centroid
relative to the fitted disk centroid (negative values are blueshifted).
Velocities are medians of 500 noise-perturbed refits,
with uncertainties spanning the 16th--84th percentiles. Mass outflow rates and mass-loading
factors use $n_e=164\,{\rm cm^{-3}}$ from the stack of 55 candidates and
$\eta=\dot{M}_{\rm out}/{\rm SFR}$; their errors propagate flux, velocity, and radius
uncertainties, but not the uncertainty in the common density or systematic uncertainties in
attenuation, geometry, and the disk template.
A: flagged as AGN by \citet{Kehoe_2024}, despite passing the external-AGN exclusion used for the parent sample.
\end{minipage}
\endgroup
\end{table*}

\section{Discussion}
\label{sec:discussion}

\subsection{Outflow incidence and detectability}
\label{sec:incidence}

We obtained 56 outflow candidates from 329 galaxies after tested with disk modeling. This corresponds to the overall outflow detection fraction of 17.0\%.
Most outflow candidates lie within $0.3$ dex of the star-forming main sequence of \citet{Speagle_2014} (Figure~\ref{fig:samples}).
Only seven objects lie more than $0.6$ dex above their corresponding main sequence, a common threshold for starbursts \citep{Rodighiero_2011}. Our detections
are therefore not limited to extreme starbursts.

    \begin{figure}[t!]
    \centering
     \includegraphics[width=0.45\textwidth]{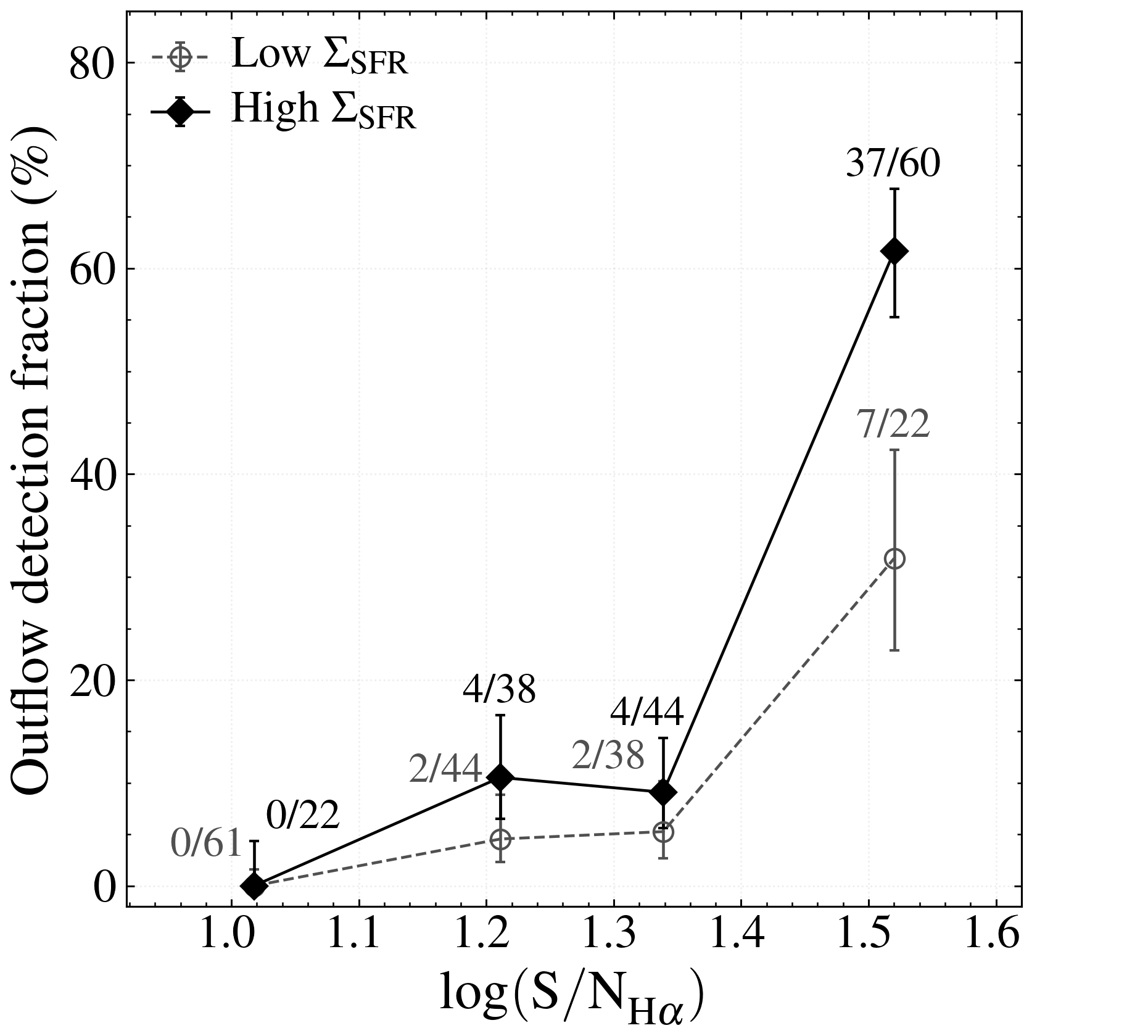}
    \caption{Detection fraction of outflow candidates shown in four ranges of integrated \ha\ S/N. Within each S/N quartile, galaxies are divided into below and above the global median \sfrsd\ of $\log\;[\Sigma_{\rm SFR,F160W}/(M_\odot\,{\rm yr}^{-1}\,{\rm kpc}^{-2})]=-0.45$. Labels denote the fraction of outflow candidates relative to the total number of galaxies in each subsample. Error bars show the 1$\sigma$ uncertainties.}
    \label{fig:detection_controlled}
    \end{figure}

Figure~\ref{fig:incidence} shows the outflow detection fraction as a function of galaxy properties: $M_\star$, SFR, and \sfrsd. We divided the 329 galaxies into quartiles of each property. Then the fraction is calculated as the ratio between the number of galaxies with broad \ha\ components identified as outflows and the total number of galaxies in that property bin. 
The outflow detection fraction remains constant with increasing stellar masses, while it marginally increases with SFR. 
On the other hand, the fraction increases consistently with \sfrsd, from 4\% to 34\%.
However, galaxies with higher \sfrsd\ also tend to have higher \ha\ S/N, so we examine how the detection fraction depends on S/N, and whether the \sfrsd\ trend remains at similar S/N.
%%%%%% 

Figure~\ref{fig:detection_controlled} shows detection fraction in 4 quartiles of integrated \ha\ S/N. In each quartile, the galaxies are divided into two groups of high and low \sfrsd\ at the median \sfrsd\ of
$\log[\Sigma_{\rm SFR}/(M_\odot\,{\rm yr^{-1}\,kpc^{-2}})]=-0.45$. The detection fraction
increases remarkably with S/N regardless of the \sfrsd. No outflows were detected among all 83
galaxies in the lowest-S/N quartile, whereas 44 of 82 galaxies (54\%) were identified as outflow
candidates in the highest-S/N quartile. This strong dependence on S/N means that the
incidence measured in a survey is set largely by its sensitivity. Studies restricted to
high-S/N spectra found higher outflow fractions. For example, \citet{Liou_2026} identified
outflows in 30\% of galaxies selected to have S/N $>50$ in either \ha\ or [O\,{\sc iii}].
Our lower overall detection fraction of 17\% therefore reflects the inclusion of galaxies
down to S/N $=5$, rather than a lower incidence of outflows.

Figure~\ref{fig:detection_controlled} also shows that, at the same S/N, galaxies with higher
\sfrsd\ are more often detected. The high-\sfrsd\ groups have higher detection fractions in
the three upper S/N quartiles, but the difference exceeds the $1\sigma$ uncertainties only in
the highest-S/N quartile (62\% vs.\ 32\%).
To quantify this result using all galaxies, we used logistic regression to describe the probability that each galaxy is detected as an outflow candidate as a function of $\log\mathrm{(S/N)_{H\alpha}}$ and \sfrsd.
We compared two models, one that predicts the detection probability from $\log\mathrm{(S/N)_{H\alpha}}$ alone, and one that uses both $\log\mathrm{(S/N)_{H\alpha}}$ and \sfrsd.
The model including \sfrsd\ matches the observed detections significantly better (\(p=0.029\)). 
The \sfrsd\ trend is therefore not simply a consequence of higher S/N.
Since \sfrsd\ combines star formation rate and galaxy size,
we also tested these two quantities separately.
At fixed S/N, smaller galaxies have a higher detection probability ($p=0.016$), whereas the total SFR has no significant effect ($p=0.71$).
The \sfrsd\ dependence is thus carried mainly by galaxy size.
Our finding is consistent with the picture that sufficient feedback energy or momentum per unit area is required for the outflowing gas to break out of the disk, as previous studies have also found 
\citep{Heckman_2002,Newman_2012,Heckman_2015}. 

In contrast, we see no evolution in outflow incidence with redshift at fixed S/N and \sfrsd,
which suggests that incidence is set by star formation intensity rather than by redshift
itself. Disk inclination also does not significantly change the detection probability. The absence of such a trend may indicate that the ionized gas outflows have wide opening angles, so that their projected velocities depend only weakly on
viewing angle, although the uncertainties of inclinations derived from axis ratios could also
hide a weak trend.

    \begin{figure*}[t!]
    \centering
    \includegraphics[width=1\textwidth]{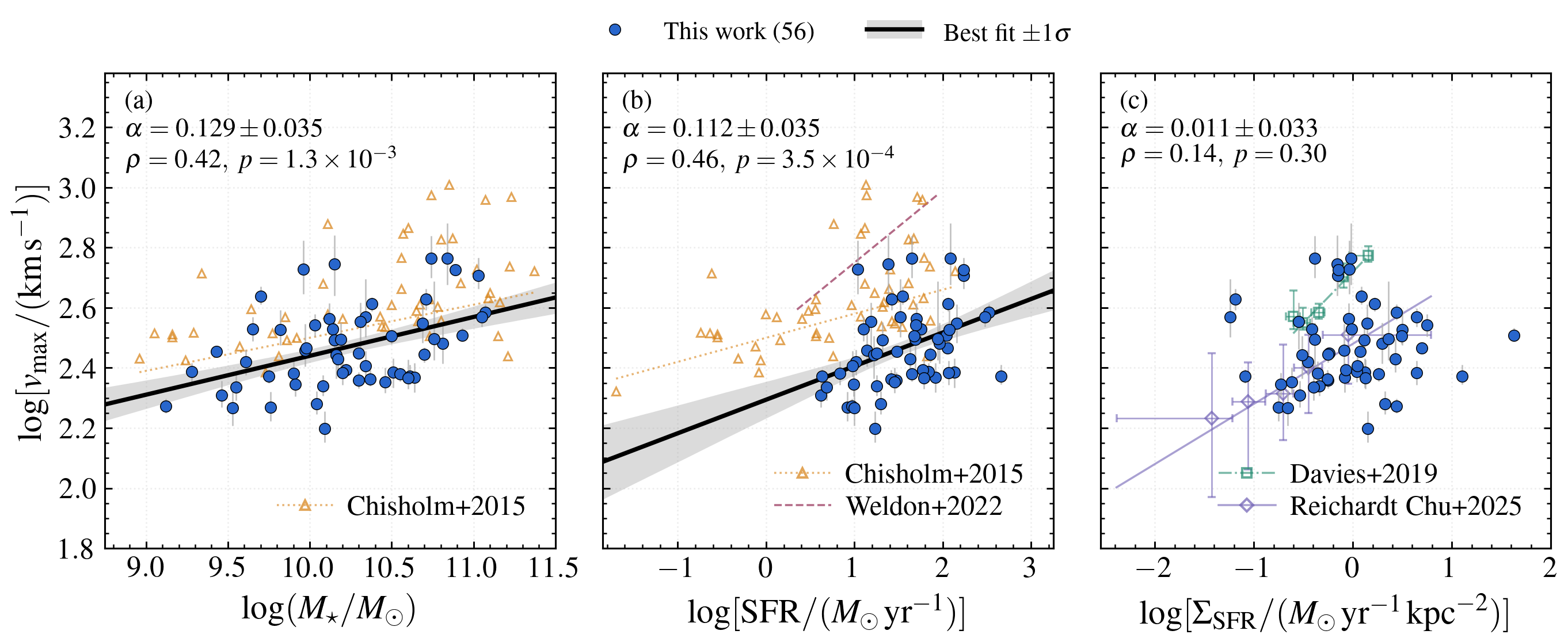}
    \caption{Maximum \ha\ outflow velocity as a function of stellar mass (left), star formation rate (middle), and SFR surface density (right) for the sample of 56 outflow candidates, with $1\sigma$ uncertainties in $v_{\rm max}$. 
    Black lines show the best-fitting log-linear relations for the full sample in the stellar-mass and SFR panels, and the shaded regions indicate their $1\sigma$ uncertainties. No fit is shown in panel (c), where the correlation is not significant. Labels give our slopes $\alpha$ and Spearman coefficients.
    Measurements from previous studies are shown for comparison, over the range of each sample. Orange triangles show local star-forming galaxies from \citet{Chisholm_2015}, with outflow velocities from Si\,{\sc ii} absorption, and the red dashed line shows the rest-UV absorption-line relation of \citet{Weldon_2022} at $z\sim2$. In panel (c), green squares show stacked \ha\ measurements at $z\sim2$ binned by local \sfrsd\ \citep{Davies_2019}, and purple diamonds show the medians of individual regions in nearby galaxies binned by local \sfrsd\ from \citet{Chu_2025}, with their best-fitting relation.}
    \label{fig:scaling-relation}
    \end{figure*}

\subsection{Outflow scaling relations}

\subsubsection{Outflow velocity}
%Discuss scaling relation in Starbursts/SF galaxies
% As the energy and momentum input from star formation increase, outflows are expected to be faster, resulting in empirical scaling relations between outflow velocity and host galaxy's properties.
% Many of the previous scaling relations are obtained from large dynamic range from intense starbursts and infrared-luminous galaxies \citep{Martin_2005, Heckman_2015}, whereas the velocity scaling relations of outflows among typical star-forming galaxies remain less well constrained.
% Fewer studies have examined outflow scaling relations in high-z star-forming galaxies, particularly using individual detections \citep{Davies_2019,Swinbank_2019,Weldon_2024}.

Figure~\ref{fig:scaling-relation} shows the maximum outflow velocity of the 56 outflow candidates derived from \ha\ as a function of stellar mass, SFR and \sfrsd.
The maximum outflow velocity correlates with stellar
mass ($\rho=0.42$, $p=1.31\times10^{-3}$), with
$v_{\rm max}\propto M_\star^{0.129\pm0.035}$. 
We also found a significant but shallow correlation between
$v_{\rm max}$ and SFR
($\rho=0.46$, $p=3.49\times10^{-4}$), with
$v_{\rm max}\propto
\mathrm{SFR}^{0.112\pm0.035}$ over $4 < \mathrm{SFR} < 450~\mathrm{M}_\odot~\mathrm{yr}^{-1}$.

%Comparison with previous studies
Our SFR slope of $0.112\pm0.035$, measured over
${\rm SFR}\sim4$--$450\,M_\odot\,{\rm yr}^{-1}$, is shallower than the relation $v_{\rm out}\propto{\rm SFR}^{0.35}$ reported by \citet{Martin_2005} for the largest observed Na I outflow velocities. Their combined sample spans dwarf starbursts to ultraluminous infrared galaxies (ULIRGs), a much wider range of SFR than our candidates.
Our slopes are instead consistent with those by \citet{Chisholm_2015}, who studied the maximum absorption-line velocities in nearby star-forming galaxies, both for SFR ($0.08\pm0.02$) and for stellar mass ($0.11\pm0.01$). Their individual galaxies
lie at slightly higher velocities than our candidates with the same stellar mass or SFR (Figures~\ref{fig:scaling-relation}a and \ref{fig:scaling-relation}b), which may reflect differences in gas tracer, velocity definition, and galaxy population.

At cosmic noon, our SFR slope is shallower than the
$v_{\rm max}\propto{\rm SFR}^{0.24\pm0.03}$ relation of \citet{Weldon_2022}, based on rest-UV absorption lines in individual galaxies. 
\citet{Liou_2026}, who used the same $v_{\rm max}$ definition as ours, found similarly weak correlations of \ha\ outflow velocity with SFR and \sfrsd, and a clearer correlation with stellar mass. 
At $z\sim2$, H$\alpha$ outflow velocities therefore appear to scale more weakly with SFR than absorption-line velocities.

While $v_{\rm max}$ correlates with SFR and stellar mass, it shows no significant correlation with \sfrsd\ ($\rho=0.14$, $p=0.30$; Figure~\ref{fig:scaling-relation}c), even though our candidates span almost three decades in \sfrsd\ ($\log\Sigma_{\rm SFR}\approx-1.3$ to $+1.6$).
Although \sfrsd\ increases the outflow detection fraction  (Section~\ref{sec:incidence}), it rarely affects the outflow velocity trend.
This suggests that \sfrsd\ is more associated with whether outflows are launched or detected than with their velocity.
Other studies find steeper relations with \sfrsd. The stacked \ha\ measurements of
\citet{Davies_2019} at $z\sim2$ follow $v_{\rm out}\propto\Sigma_{\rm SFR}^{0.34\pm0.10}$ over a
narrower range ($\log\Sigma_{\rm SFR}\approx-0.6$ to $+0.2$) than our sample, and lie above most
of our candidates.
The DUVET relation for nearby galaxies \citep[slope $0.20\pm0.01$;][]{Chu_2025}
is driven largely by regions with $\log\Sigma_{\rm SFR}\lesssim-1$, where we have almost no
candidates. Over the range we share, our velocities are comparable to their binned measurements
and show a similarly weak dependence on \sfrsd.

These comparisons suggest that our shallower relations are not in tension with earlier work, but reflect differences in what is measured in each galaxy.
The steeper \sfrsd\ relations of \citet{Davies_2019} and \citet{Chu_2025} link the outflow velocity to the \sfrsd\ of individual regions within galaxies.
We instead use one average value per galaxy, which mixes the most intense star-forming regions with the rest of the disk. Similarly, the steep SFR relation of
\citet{Martin_2005} is dominated by starbursts and ULIRGs, whereas most of our candidates are typical main-sequence galaxies.
Our results therefore characterize outflow properties in typical
star-forming galaxies at cosmic noon, measured over the entire galaxy.

\subsubsection{Mass loading factor}

\begin{figure}[t!]
    \centering
    \includegraphics[width=0.5\textwidth,]{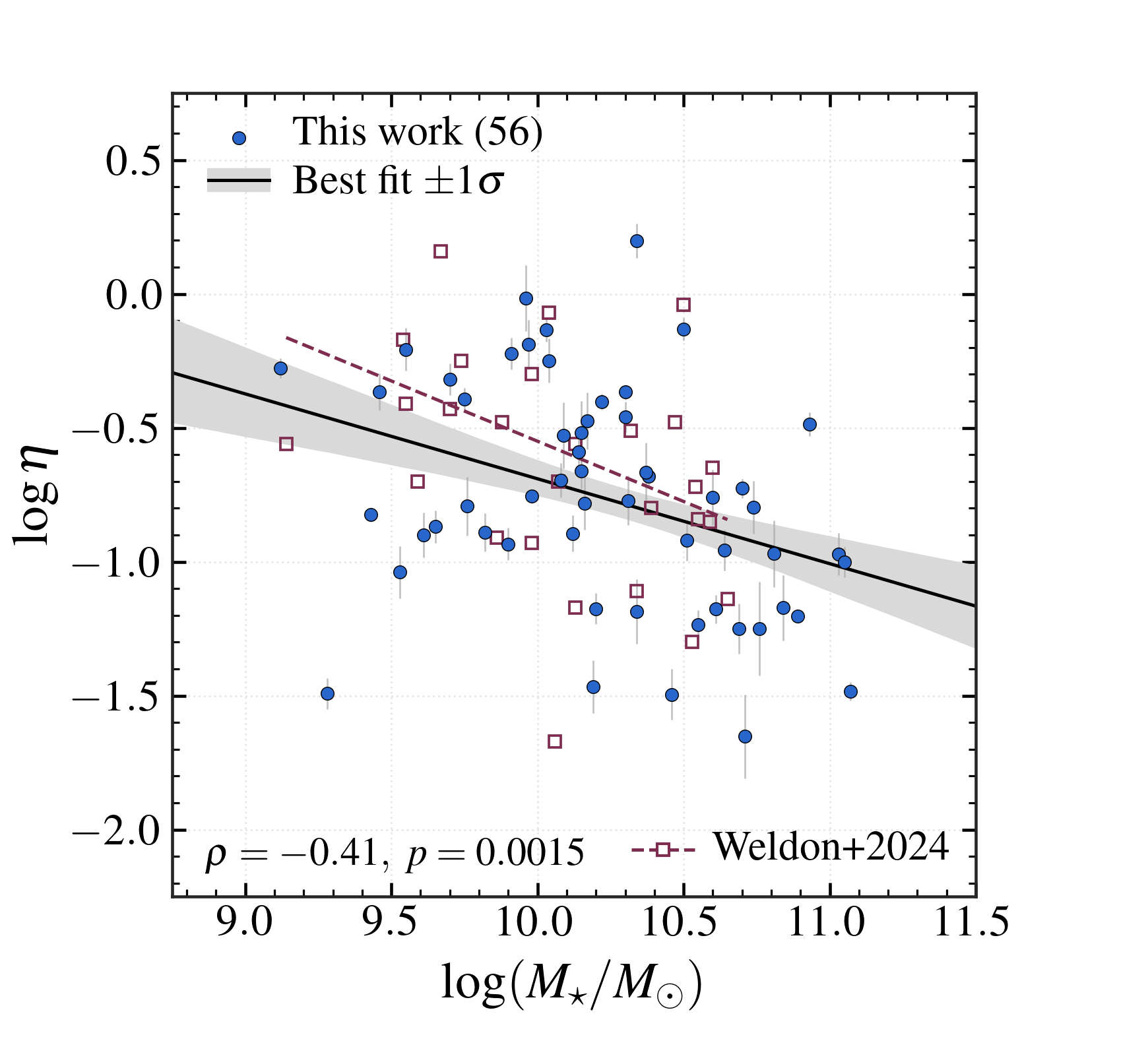}
    \caption{Ionized-gas mass-loading factor as a function of stellar mass for the 56 outflow candidates.
    The black line shows the best-fitting relation, and the gray shaded region shows the $1\sigma$ uncertainty.
    Open squares show the individual measurements of \citet{Weldon_2024} for galaxies at $z\sim2$ with broad \ha\ emission, and the dashed line shows their best-fitting relation, $\eta_{\rm ion}\propto M_\star^{-0.45}$, over the stellar-mass range of their sample. 
    Our mass-loading factors assume $n_e=164~{\rm cm^{-3}}$, $v_{\rm out}=v_{\rm max}$, and $R_{\rm out}=R_{\rm e,F160W}$.}
    \label{fig:mass-loading}
    \end{figure}

We calculated the mass-loading factor of the ionized gas, $\eta_\mathrm{ion}=\dot{M}_{\rm out}/{\rm SFR}$, and examined whether it depends on galaxy properties.
For the 56 outflow candidates, we found a decrease of the mass-loading factor with stellar mass: $\eta_\mathrm{ion}\propto M_\star^{-0.32\pm0.12}$, with $\rho=-0.41$ and $p=1.55\times10^{-3}$, as shown in
Figure~\ref{fig:mass-loading}.
This trend is roughly consistent with
$\eta_{\rm ion}\propto M_\star^{-0.45\pm0.06}$ reported by \citet{Weldon_2024} for galaxies at $z\sim2$ with broad \ha\ emission, as shown in Figure \ref{fig:mass-loading}.

This trend is qualitatively consistent with the idea that outflows in more massive galaxies carry less ionized gas relative to their ongoing star formation.
The mass-loading factors also
depend on the electron density, attenuation, and outflow radius. 
We assumed a single density, $n_e=164~\mathrm{cm}^{-3}$, for all candidates, a different density would shift all mass-loading factors by the same amount without changing their slope on stellar mass.
For example, adopting $n_e=300~\mathrm{cm}^{-3}$ \citep{Liou_2026} would lower all $\eta_{\rm ion}$  by $0.26$ dex.
In contrast, differences in attenuation or outflow radius among individual galaxies could affect both normalization and the slope.
These measurements also constrain only the ionized phase of outflows, and do not directly establish the total mass removed from the galaxy or
whether the gas escapes its halo.

\subsection{Comparison with Low-Ionization Interstellar Absorption-Line Kinematics}

In local galaxies, outflows traced in absorption and emission are closely connected.
\citet{Xu_2025} found that, in 33 nearby starbursts, the outflow velocities derived from the emission lines scale with
those obtained from the low-ionization (LIS) absorption lines as $v_{95,{\rm H\alpha}}=(0.68\pm0.09)\,v_{95,{\rm abs}}$. They
interpreted this with models in which the outflow density decreases but its velocity increases
with radius, so that emission traces denser, slower gas closer to the center of the galaxy. The offset of
the \citet{Chisholm_2015} absorption-line derived velocities above our \ha\ velocities in
Figures~\ref{fig:scaling-relation}a and b is consistent with this picture.

\begin{figure}[t]
    \centering
    \includegraphics[width=0.5\textwidth]{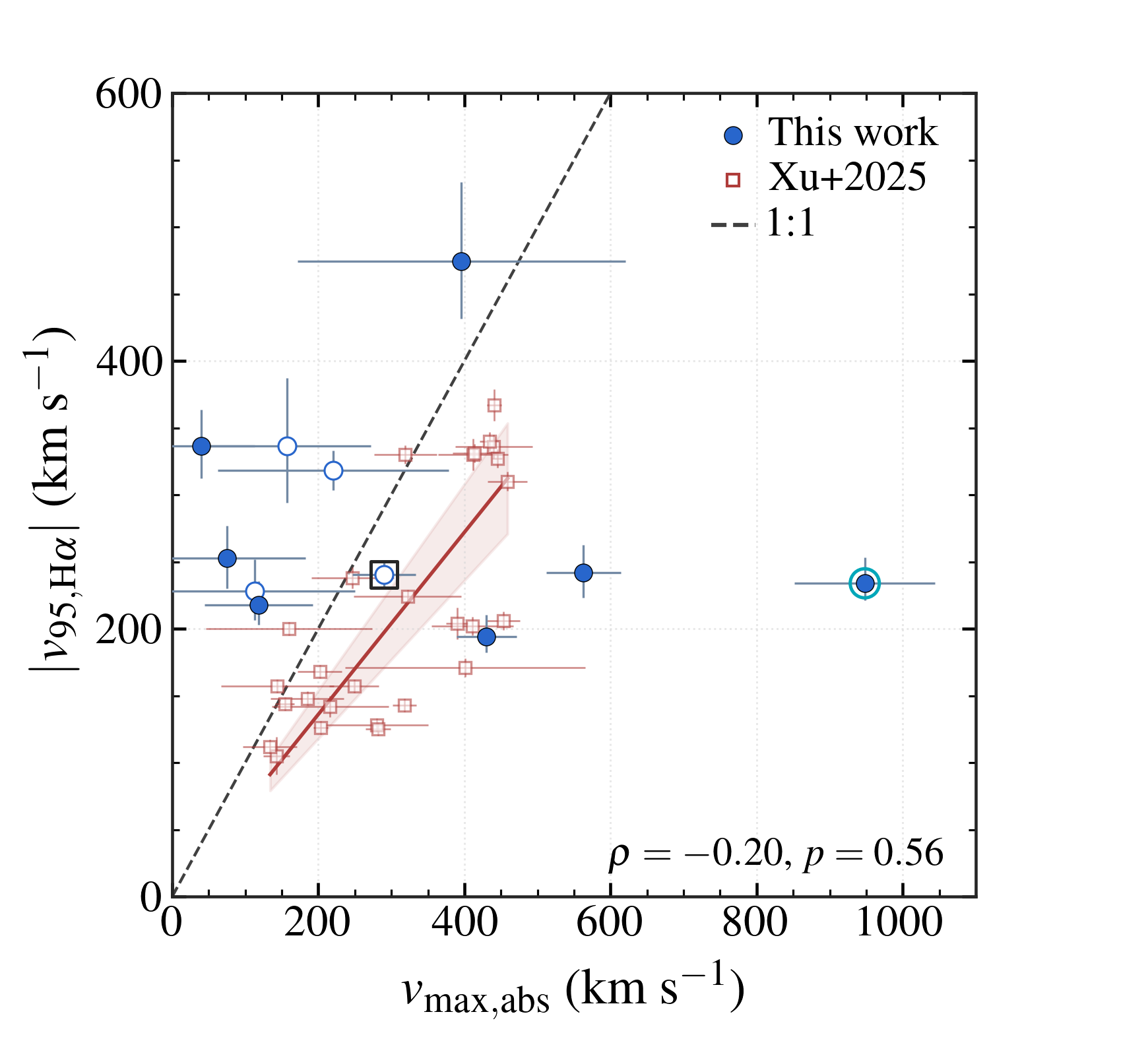}
    \caption{H$\alpha$ $v_{95}$ versus LIS maximum velocity for our 11 outflow candidates with absorption-line measurements from \citet{Kehoe_2024} (blue circles, 1$\sigma$ uncertainties). Filled and open circles mark galaxies with and without a rest-UV outflow classification, respectively. The cyan ring marks COS4\_04519, whose LIS velocity is uncertain (E.~Kehoe, private communication), and the black square marks the AGN GS4\_40768. Red squares and the red line show the local starbursts of \citet{Xu_2025} and their best-fitting relation. The dashed line marks 1:1 relation.
    \label{fig:LIS_comparison}
    }
\end{figure}

Twelve of our 56 H$\alpha$ outflow candidates have LIS absorption-line measurements in the catalog by \citet{Kehoe_2024}. \citet{Kehoe_2024} classified a galaxy as hosting a rest-UV outflow when its LIS or Ly$\alpha$ centroid is offset from the systemic velocity by more than $1\sigma$, and seven of our 12 galaxies meet this criterion. Their maximum LIS velocity is measured at the blue edge of the absorption profile, where the absorption reaches the continuum level. For H$\alpha$, we use $v_{95}$, the velocity enclosing 95\% of the broad blue-side flux relative to the narrow-line peak, to match the definition by \citet{Xu_2025} for comparison purpose. Table~\ref{tab:lis_ha_comparison} lists the velocities of all 12 galaxies with available LIS measurement. Eleven galaxies with the reported LIS maximum velocities are plotted in Figure \ref{fig:LIS_comparison}, while GS4\_38116 has only an LIS velocity-centroid measurement.

\begin{table*}[t]
\centering
\caption{LIS absorption-line velocities from \citet{Kehoe_2024} and \ha\ outflow velocities for the 12 galaxies in common with our outflow sample.\label{tab:lis_ha_comparison}}
\begin{tabular*}{\textwidth}{@{\extracolsep{\fill}}lcccc}
\hline\hline
Target & $z$ & $\Delta v_{\rm LIS}$ & $\Delta v_{\rm max,LIS}$ & $|v_{95,{\rm H}\alpha}|$ \\
 & & (km\,s$^{-1}$) & (km\,s$^{-1}$) & (km\,s$^{-1}$) \\
\hline
COS4\_04519 & 2.2285 & $-185\pm80$ & $-948\pm96$ & $234_{-13}^{+19}$ \\
COS4\_13174 & 2.0971 & $-278\pm184$ & $-396\pm224$ & $474_{-43}^{+59}$ \\
COS4\_13701 & 2.1664 & $-41\pm51$ & $-113\pm137$ & $228_{-22}^{+24}$ \\
COS4\_17519 & 1.7078 & $105\pm152$ & $-220\pm158$ & $318_{-14}^{+15}$ \\
COS4\_18358 & 1.6485 & $-20\pm49$ & $-75\pm107$ & $253_{-23}^{+24}$ \\
COS4\_20595 & 1.6547 & $-183\pm19$ & $-118\pm74$ & $218_{-15}^{+17}$ \\
COS4\_25229 & 2.1808 & $-72\pm17$ & $-430\pm41$ & $194_{-12}^{+16}$ \\
GS4\_38116$^{\rm D}$ & 2.1965 & $-30\pm116$ & --- & $255_{-21}^{+30}$ \\
GS4\_40679$^{\rm D}$ & 2.4080 & $209\pm63$ & $-157\pm115$ & $337_{-43}^{+50}$ \\
GS4\_40768$^{\rm A}$ & 2.3033 & $82\pm19$ & $-290\pm43$ & $240_{-9}^{+10}$ \\
GS4\_42363 & 2.1408 & $-218\pm26$ & $-563\pm51$ & $242_{-19}^{+21}$ \\
GS4\_46938 & 2.3323 & $-80\pm15$ & $-40\pm73$ & $336_{-24}^{+27}$ \\
\hline
\end{tabular*}
\vspace{4pt}
\begin{minipage}{\textwidth}
\footnotesize
\textbf{Note.} $\Delta v_{\rm LIS}$ is the absorption centroid and $\Delta v_{\rm max,LIS}$ is the blue-edge velocity, both relative to the systemic redshift adopted by \citet{Kehoe_2024}. $|v_{95,{\rm H}\alpha}|$ is the velocity enclosing 95\% of the broad blue-side \ha\ flux relative to the narrow-line peak, as plotted in Figure~\ref{fig:LIS_comparison}. \ha\ velocities are medians of 500 noise-perturbed refits, with 16th--84th percentile uncertainties. A: Flagged as an AGN by \citet{Kehoe_2024}. D: Repeated published entries. For each LIS quantity we use the entry with the smallest quoted uncertainty. GS4\_38116 has no published blue-edge velocity and is not plotted.
\end{minipage}
\end{table*}

The 11 galaxies show no significant correlation between the two velocities ($\rho=-0.20$, $p=0.56$), and the result does not change when we exclude COS4\_04519, whose LIS velocity is uncertain ($\rho=-0.14$, $p=0.70$ for the remaining ten).
In addition, the H$\alpha$ outflow speed is higher than the LIS speed in seven of the 11 galaxies, whereas in local starbursts the H$\alpha$ speed is typically lower than the absorption-line speed \citep{Xu_2025}. These differences may partly come from the absorption-line measurements. Several LIS velocities have large uncertainties and are consistent with zero, and the blue edge of the absorption profile is harder to measure in low-S/N spectra, which tends to lower the measured maximum velocity. 
The two samples are also different.
The \citet{Xu_2025} galaxies are compact, low-mass local starbursts with \sfrsd\
reaching $\sim100~M_\odot\,{\rm yr^{-1}\,kpc^{-2}}$, whereas our matched galaxies are massive
($\log M_\star\approx10.2$), extended main-sequence objects at $z\approx2$ with a median \sfrsd\
of $\sim1.4~M_\odot\,{\rm yr^{-1}\,kpc^{-2}}$. 
In extended sources, outflows can arise from many
regions, so absorption against the extended stellar continuum might not sample the same gas as the \ha\ emission. 
Our results therefore suggest that, at $z\sim2$, emission and absorption lines may trace different components of the outflow rather than the same outflow at different radii observed in the local universe, 
although the small size of samples might limit this conclusion.

\subsection{Beam Smearing Effect}
\label{sec:beam_smearing}

Broad emission in an integrated spectrum is not necessarily produced by gas outflows. As described in Section~\ref{sec:kin_maps}, beam smearing broadens the line profile in each spaxel, so the integrated spectrum of a rotating disk without any outflow can still show broad wings \citep{Concas_2022}. Here we estimate how large this broadening is and how it affects outflow detection.

The amount of broadening depends on how much the rotation velocity changes across one PSF. For our median PSF FWHM of $0.44$\signarcsec\ and a typical velocity gradient of $160~\mathrm{km\,s^{-1}\,arcsec^{-1}}$, the velocity changes by about $70~\mathrm{km\,s^{-1}}$ across the PSF, which broadens the line by $\sigma_{\rm BS}\approx70/2.355\approx30~\mathrm{km\,s^{-1}}$. Added in quadrature to an intrinsic dispersion of about $52~\mathrm{km\,s^{-1}}$, this raises the measured dispersion to $60~\mathrm{km\,s^{-1}}$, about 15\% higher. This simple estimate is a lower limit, because the observed velocity gradient is already smoothed by the PSF, so the true gradient is actually larger. 
Our disk models avoid this problem by applying the PSF to the intrinsic disk.

To measure the broadening directly, we compare the width of each disk model with the width expected from the intrinsic dispersion and instrumental broadening alone, $\sqrt{\sigma_0^2+\sigma_{\rm inst}^2}$. Across our sample, beam smearing adds a median of $50~\mathrm{km\,s^{-1}}$ in quadrature

% To decide when this broadening matters, we compare it with the measured line width. Across one PSF, the velocity
% changes by about ${\rm FWHM}_{\rm PSF}\,|\nabla v_{\rm obs}|$, which adds a dispersion
% $\sigma_{\rm BS}\approx{\rm FWHM}_{\rm PSF}\,|\nabla v_{\rm obs}|/2.355$.
% We then defined a broadening ratio ($\mathcal{R}_{\rm BS}$) as follows:

% \begin{equation}
%     \mathcal{R}_{\rm BS} = \frac{\sigma_{\rm BS}}{\sigma_{\rm corr}}\approx
%     \frac{\mathrm{FWHM}_{\rm PSF}
%     |\nabla v_{\rm obs}|}
%     {2.355\sqrt{\sigma_{\rm obs}^{2}
%     -\sigma_{\rm inst}^{2}}}
%     \label{eq:beam_smearing_check}
% \end{equation}
% where $\sigma_{\rm corr}$ is the LSF-corrected dispersion.
% For our median PSF FWHM of $0.44$\signarcsec, an observed velocity gradient of $160~\mathrm{km\,s^{-1}\,arcsec^{-1}}$ gives a beam smearing dispersion of about $30~\mathrm{km\,s^{-1}}$, which overestimates an observed LSF-corrected dispersion of $60~\mathrm{km\,s^{-1}}$ by about $15\%$.
% This estimate is a lower limit, because the observed gradient is already smoothed by the PSF.
% By applying the PSF to the intrinsic disk, our models
% avoid this problem, and in our sample they add a median of $50~\mathrm{km\,s^{-1}}$ in
% quadrature to the intrinsic and instrumental width, comparable to $\sigma_0$ itself.

    \begin{figure*}[tbp]
    \centering
\includegraphics[width=0.9\textwidth,keepaspectratio]{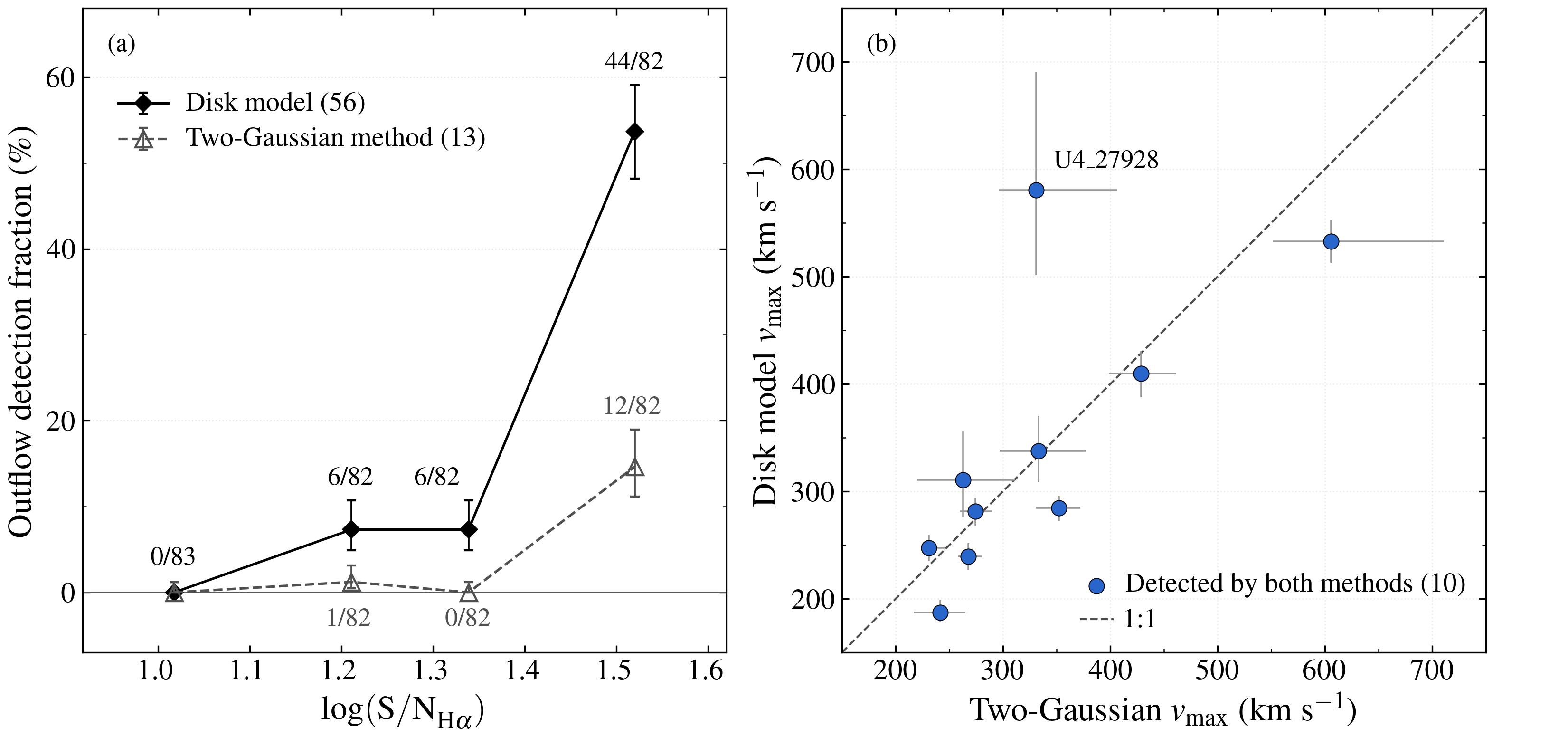}
    \caption{Comparison of our disk model with a narrow-plus-broad Gaussian decomposition of the same velocity-shifted spectra. (a) Outflow detection fraction in quartiles of integrated \ha\ S/N for the disk model (56) and the Gaussian fits (13). Labels give the number of detections and galaxies in each quartile, and error bars show $1\sigma$ uncertainties. (b) $v_{\rm max}$ from both methods for the ten galaxies detected by both, with $1\sigma$ uncertainties. The dashed line marks the 1:1 relation.}
    \label{fig:detection_compare_Gaussian}
\end{figure*}

To test how this broadening affects outflow detection, we fitted the same 329 velocity-shifted spectra with a traditional narrow-plus-broad Gaussian model. We required only that the broad component be wider than the narrow one, and applied the same selection criteria as for the disk model ($\Delta{\rm BIC}\geq10$ and $A_{\rm broad}/\delta A_{\rm broad}\geq3$). 
The Gaussian fits yield only 13 outflow detections, compared with 56 from the disk model taking into account the beam smearing effect (Figure~\ref{fig:detection_compare_Gaussian}a).
Among these, 10 galaxies are detected by both methods, 46 only by the disk model, and 3 only by the Gaussian fits.
The disk model finds more outflows at all S/N, and the 46 candidates detected only by the disk model have a lower median S/N than those detected by both methods (31 and 48, respectively).
The difference occurs mainly because a free narrow Gaussian broadens to absorb the beam-smeared disk emission, together with weaker outflow wings, as illustrated for COS4\_13701 in Figure~\ref{fig:forward_model_example}. 

For the ten galaxies detected by both methods, their velocities lie close to the 1:1 relation, with a median difference of only $+7~{\rm km\,s^{-1}}$ (Figure~\ref{fig:detection_compare_Gaussian}b).
The largest difference is U4\_27928, whose disk emission is broad ($\sigma_{\rm disk}\approx94~\mathrm{km\,s^{-1}}$), and the Gaussian component mainly captures this emission ($\sigma_{\rm broad}\approx160~\mathrm{km\,s^{-1}}$), whereas the disk model accounts for it and fits only the faint high-velocity wings.

We adopted the disk model because it predicts the shape of the disk emission in advance, from the observed kinematic maps and the PSF. In a two-component Gaussian fit, we must separate the two components using the integrated spectrum alone, where the width of the narrow component and the broad wing can trade off.
Since our disk model reproduces the observed surface-brightness and velocity maps of each
galaxy, broad emission beyond the disk model cannot be explained by the rotating disk. We therefore interpret such emission as a possible signature of outflowing gas.

\section{Summary}
\label{sec:summary}
In this study, we searched for ionized gas outflows in star-forming galaxies at $0.6<z<2.7$ selected from the \kmos\ survey. 
From a parent sample of 433 galaxies, 329 have sufficient valid spaxels to construct disk models and test for additional broad emission.
%We modeled the line profile of each galaxy's rotating disk, including beam smearing effect and instrumental broadening, and applied the same velocity shifting as for the observed spectra.
We identified 56 outflow candidates, corresponding to 17.0\% of the tested galaxies.
Our results are summarized as follows.

\begin{enumerate}
    \item The outflow detection fraction increases steeply with the integrated \ha\ S/N, from 0\% at S/N $< 13$ to 54\% at S/N $> 26$, so outflow fractions measured from low-S/N spectra might underestimate the true incidence. At fixed S/N, galaxies with higher \sfrsd\ are more likely to show outflows ($p=0.029$), mainly because they are smaller rather than because of the higher SFR. Outflows therefore appear to break out of the disk more easily when star-forming region is compact.

    \item The maximum outflow velocity $v_{\rm max}$ ranges from $158$ to $582~\mathrm{km\,s^{-1}}$, with a median of $283~\mathrm{km\,s^{-1}}$.
    They correlate with SFR, with $v_{\rm max}\propto \mathrm{SFR}^{0.112\pm0.035}$, measured over $4<{\rm SFR}<450\,\rm~M_\odot\,{\rm yr^{-1}}$ ($\rho=0.46$, $p=3.49\times10^{-4}$), but not with \sfrsd\ ($\rho=0.14$, $p=0.30$). These relations are shallower than those of local starbursts and spatially resolved studies, possibly because galaxy-averaged \sfrsd\ calculated in our study dilutes the contribution of the most intense star-forming regions.
    
    \item By adopting $n_e=164$ cm$^{-3}$ from stacked [S\,{\sc ii}] emission, the ionized mass-loading factor decreases with stellar mass, $\eta_{\rm ion}\propto M_\star^{-0.32\pm0.12}$ ($\rho=-0.41$, $p=1.55\times10^{-3}$), consistent with the scenario in which shallower gravitational potentials allow more gas to escape.

    \item The H$\alpha$ and LIS absorption-line velocities of the 11 candidates with both measurements show no significant correlation ($\rho=-0.20$, $p=0.56$), unlike the tight relation found in local starbursts. In extended star-forming galaxies at $z\sim2$, emission and absorption lines may trace different parts of the outflow. However, the small number of samples and uncertain absorption velocities might limit this interpretation.

    \item Beam smearing can broaden the disk emission line by an amount comparable to the intrinsic dispersion. A traditional narrow-plus-broad Gaussian decomposition of the same spectra detects 13 outflows, compared with the 56 candidates obtained from the disk model accounting for beam smearing. This is because a free narrow component absorbs the beam-smeared emission together with weaker outflow wings. For galaxies detected by both methods, the outflow velocities mostly agree, so modeling the disk mainly increases the potential of detecting gas outflow in galaxies, particularly in lower-S/N spectra.
\end{enumerate}

This work shows that broad ionized emission can be identified in individual star-forming galaxies at cosmic noon after accounting for the rotating disk in each galaxy. Our measurements suggest that the compactness of star formation regulates whether outflows emerge from typical star-forming galaxies, whereas their velocities and mass loading factors scale with SFR and stellar mass. Spatially resolved spectroscopy with adaptive optics or JWST can further test this picture by locating where in each disk the outflows are launched.

\section*{Acknowledgments}
\begin{acknowledgments}
This research project has been supported by the National
Research Council of Thailand (NRCT): N41A640219. 
S.Y. was supported by Mahidol University (Fundamental Fund: fiscal year 2027 by National Science Research
and Innovation Fund (NSRF)).
\end{acknowledgments}

\software{Astropy \citep{Astropy_2018, Astropy_2022},
          NumPy \citep{Harris_2020},
          SciPy \citep{Virtanen_2020},
          Matplotlib \citep{Hunter_2007},
          pandas \citep{McKinney_2010},
          statsmodels \citep{Seabold_2010},
          photutils \citep{Bradley_photutils}.}
          
\newpage
\bibliography{reference}{}

\appendix

\section{Multi-Wavelength ancillary data}
\label{appendix:multi_wave_data}
We identified active galactic nuclei (AGN) using ancillary X-rays, mid-infrared, and radio observations.
Objects that satisfy any of the following criteria are classified as AGN. 
    
    \subsection{X-rays}
    We used three X-ray catalogs from Chandra observations in three different fields, i.e., Chandra Deep Field-South Survey: $7$ Ms Source Catalogs  \citep[CDF-S,][]{Luo_2017}, Chandra X-UDS Survey \citep{Kocevski_2018}, and Chandra $4.6$ Ms COSMOS Legacy Survey \citep{Civano_2016}.
    We matched the positions of each target to the Chandra catalogs using a matching radius of $1$\signarcsec, yielding a total of 80 X-ray counterparts.
    For CDF-S and COSMOS fields, we adopted the AGN classifications provided by the catalogs, which are based mainly on the X-ray luminosity, the X-ray spectral shape, and the X-ray-to-optical flux ratio. 
    The X-UDS catalog did not provide an AGN classification flag.
    We therefore classified an object as X-ray AGN when 
    $\log L_X>42$ erg s$^{-1}$ \citep{Genzel_2014,FS_2019}, where $L_X$ is the absorption-corrected luminosity at the rest-frame 2-10 keV, or $\log N_\mathrm{H}>24$ cm$^{-2}$ for a Compton-thick AGN, whose X-ray emission is heavily absorbed that they fall below the luminosity threshold \citep{Comastri_2004}.
    Using these criteria, we identify 61 X-ray AGNs in the full \kmos\ catalog.
        
    \subsection{Mid-Infrared}
    We cross-matched the \kmos\ galaxies with the ALLWISE catalog \citep{Cutri_2021} using a matching radius of 2\signarcsec, yielding 177 WISE counterparts.
    We identified mid-infrared AGN candidates using the color criterion of $W1-W2>0.8$ in the Vega magnitude system \citep{Stern_2012}, where the $W1$ and $W2$ correspond to filters centered at 3.4 and 4.6 $\mu$m, respectively.
    This criterion identifies objects whose mid-infrared emission comes from hot dust heated by an AGN.
    We identified 33 MIR AGNs in the full \kmos\ catalog.
        
    \subsection{Radio}
    We searched for radio counterparts of \kmos\ samples with the available 1.4-GHz radio catalogs in three fields: the VLA-COSMOS Deep Project catalog for COSMOS \citep{Schinnerer_2010}, the Extended Chandra Deep Field-South catalog for GOODS-S \citep{Miller_2013}, and the Subaru/XMM--Newton Deep Field catalog for UDS \citep{Simpson_2006}.
    Using a matching radius of 2\signarcsec, we identified
    25 radio counterparts in the full \kmos\ catalog.
    
    We then calculated the rest-frame 1.4GHz luminosity as:
    \begin{equation}
    L_{1.4\,{\rm GHz}}
    = 4\pi D_{\rm L}^{2}S_{1.4\,{\rm GHz}}(1+z)^{-(1+\alpha)},
    \end{equation}
    where $S_{1.4\,{\rm GHz}}$ is the observed flux density, $D_{\rm L}$ is the luminosity distance, and we assumed a radio spectral index of $\alpha=-0.7$ ($S_\nu\propto\nu^\alpha$) for optically-thin synchrotron emission.
    
    Following \citet{Harrison_2015}, we classified sources with $\log_{10}[L_{1.4\,\mathrm{GHz}}/
    (\mathrm{W\,Hz^{-1}})]>24$ as a radio AGN. 
    Above this radio luminosity threshold, the emission is often dominated by AGN activity rather than star formation.
    We noted that this criterion may miss AGNs with low radio luminosity. 
    We identified 11 radio-luminous AGNs from this criterion.

Among the 490 galaxies remaining after the first two selection steps (Section~\ref{sec:sample}), 57 satisfy at least one of these criteria and were excluded from our parent sample. 

\section{Spectral decomposition of \texorpdfstring{H$\alpha$}{H-alpha} emission}
\label{sec:appendix_spectral_fitting}

In this section, we show the spectral fitting of the \ha\ emission line for all 56 outflow candidates.

\begin{figure*}[p]
\centering
\includegraphics[width=\textwidth,height=0.88\textheight,keepaspectratio]
{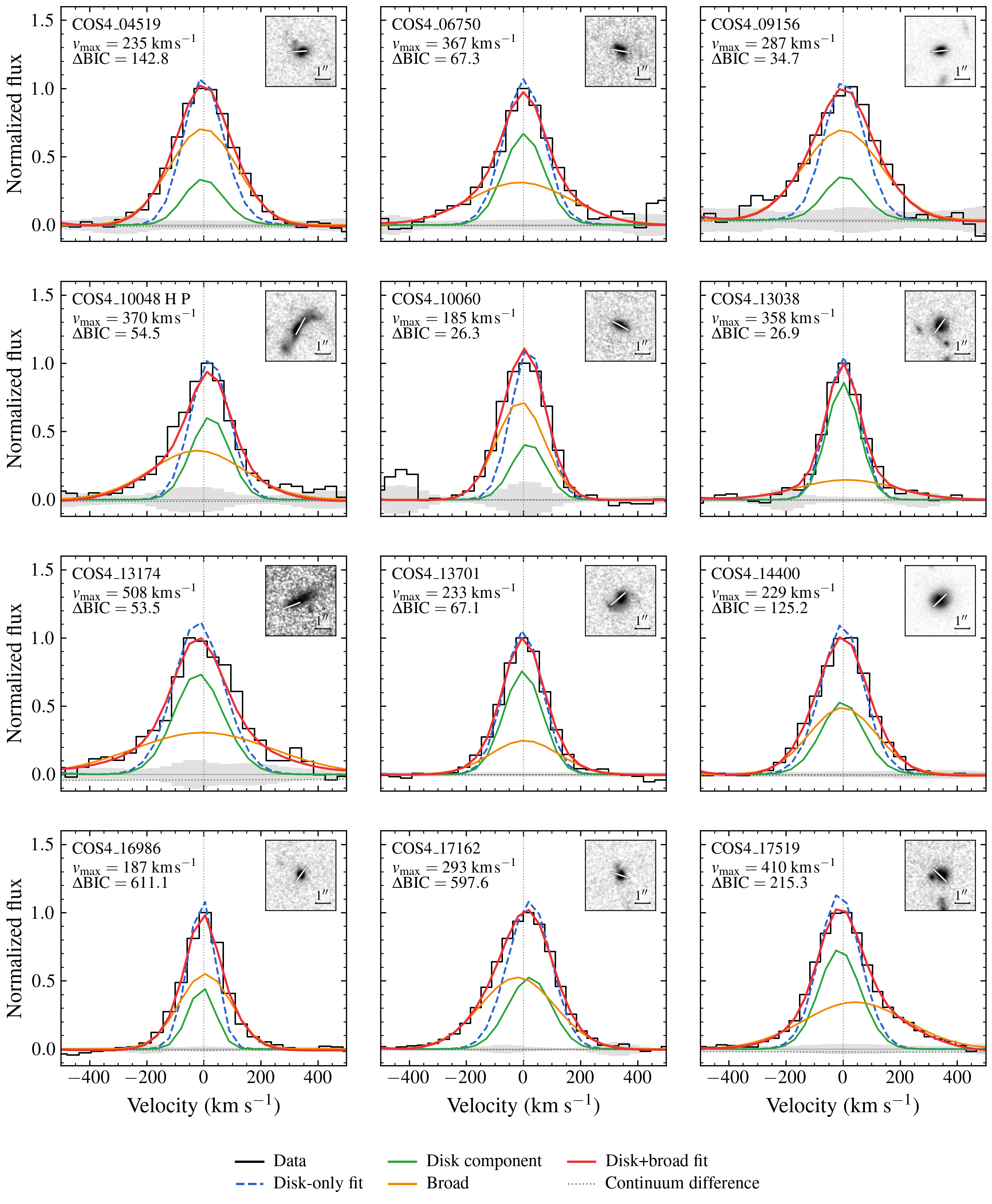}
\caption{Spectral decompositions of the \ha\ outflow candidates. The black histogram shows the observed continuum-subtracted spectrum, the blue dashed curve shows the disk-only model, the green line shows the disk component in the disk+broad fit, the orange line shows the broad \ha\ component, and the red curve shows the total disk+broad model.
Gray shaded region shows the $1\sigma$ flux uncertainty. Insets show the HST/F160W cutouts; the white line marks the disk-model PA, and the scale bar is 1\signarcsec.}
\label{fig:appendix_spectra_1}
\end{figure*}

\begin{figure*}[p]
\centering
\addtocounter{figure}{-1}
\includegraphics[width=\textwidth,height=0.88\textheight,keepaspectratio]{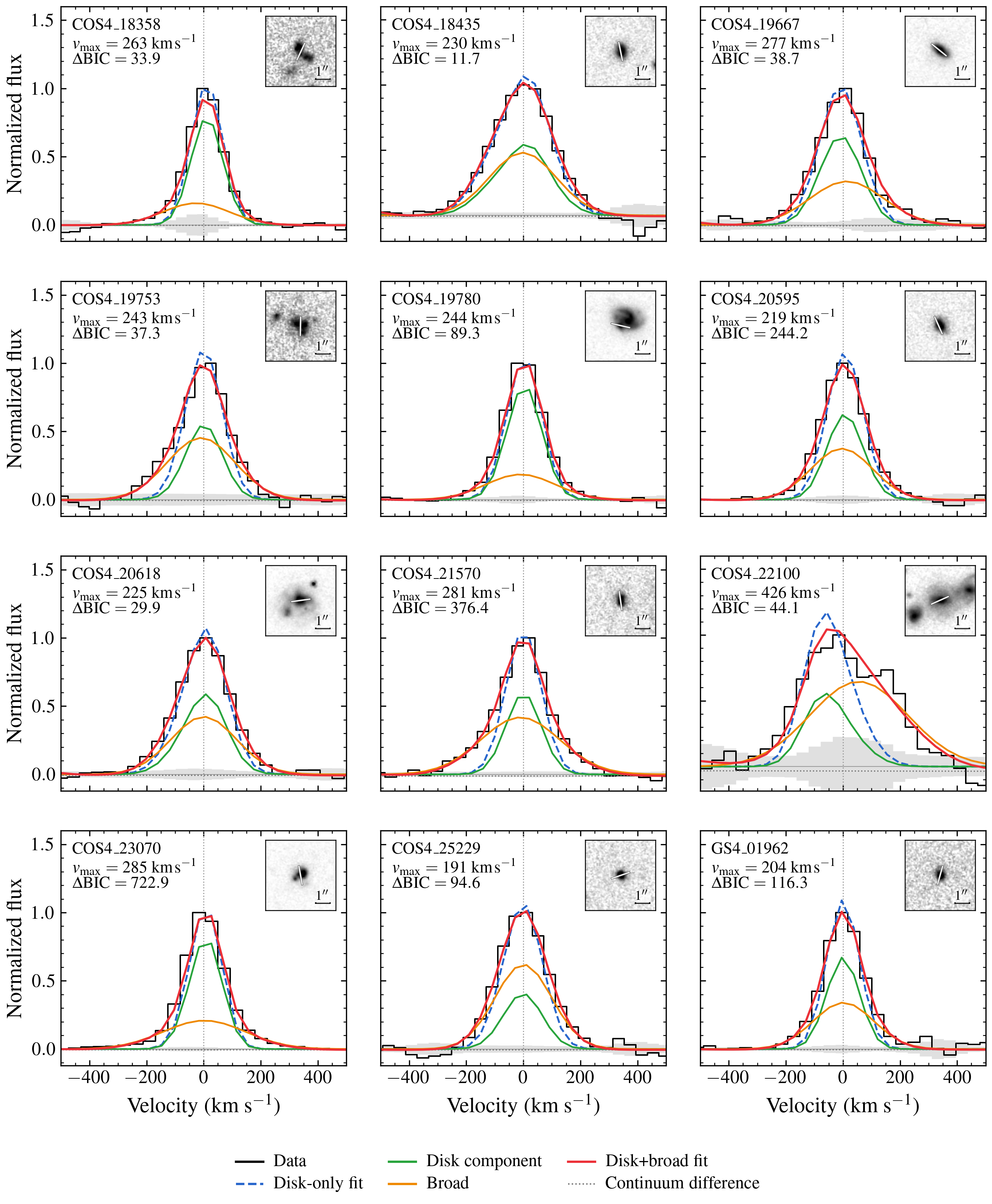}
\caption{(continued)} 
\label{fig:appendix_spectra_2}
\end{figure*}

\begin{figure*}[p]
\centering
\addtocounter{figure}{-1}
\includegraphics[width=\textwidth,height=0.88\textheight,keepaspectratio]{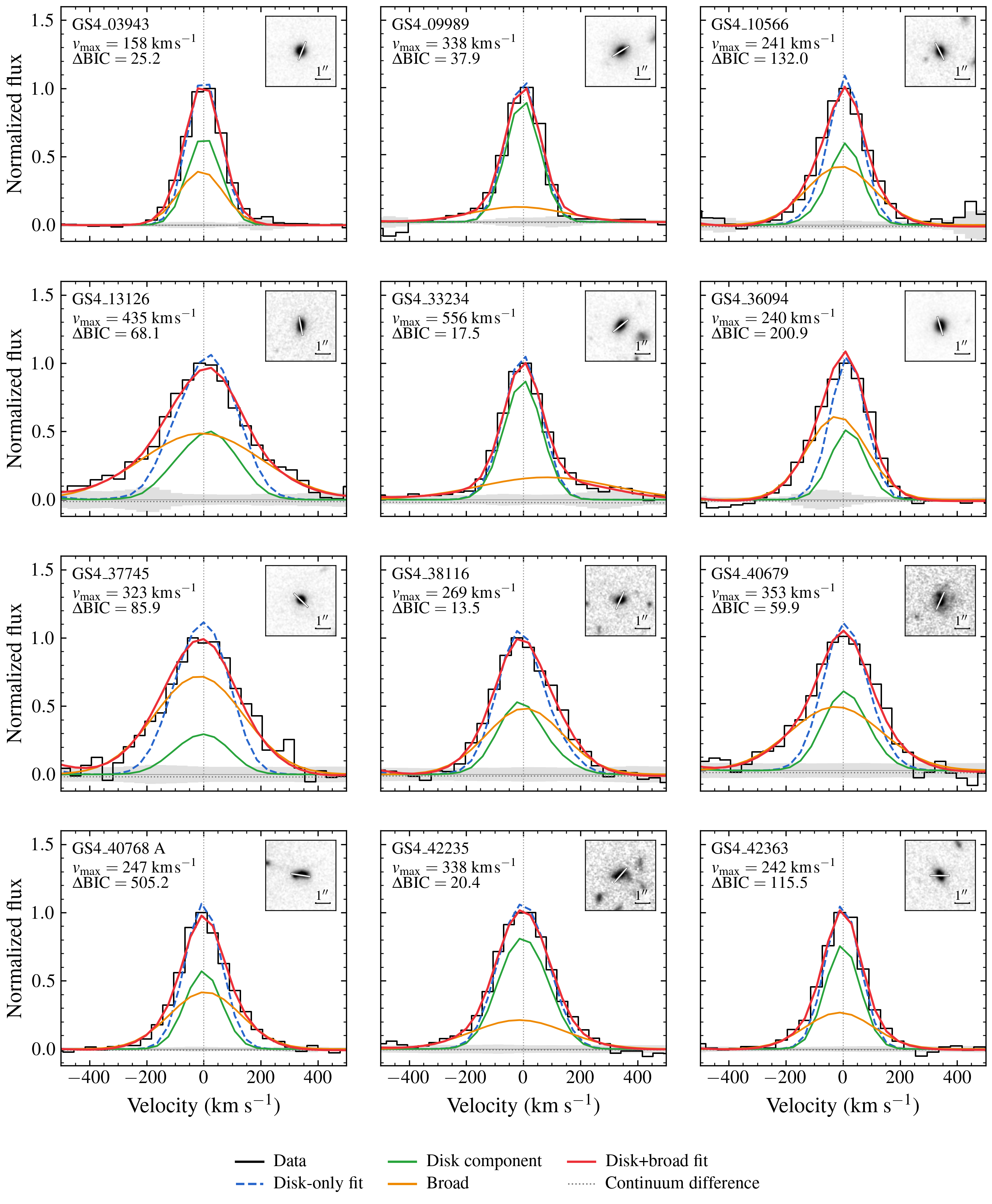}
\caption{(continued)} 
\label{fig:appendix_spectra_3}
\end{figure*}

\begin{figure*}[p]
\centering
\addtocounter{figure}{-1}
\includegraphics[width=\textwidth,height=0.88\textheight,keepaspectratio]{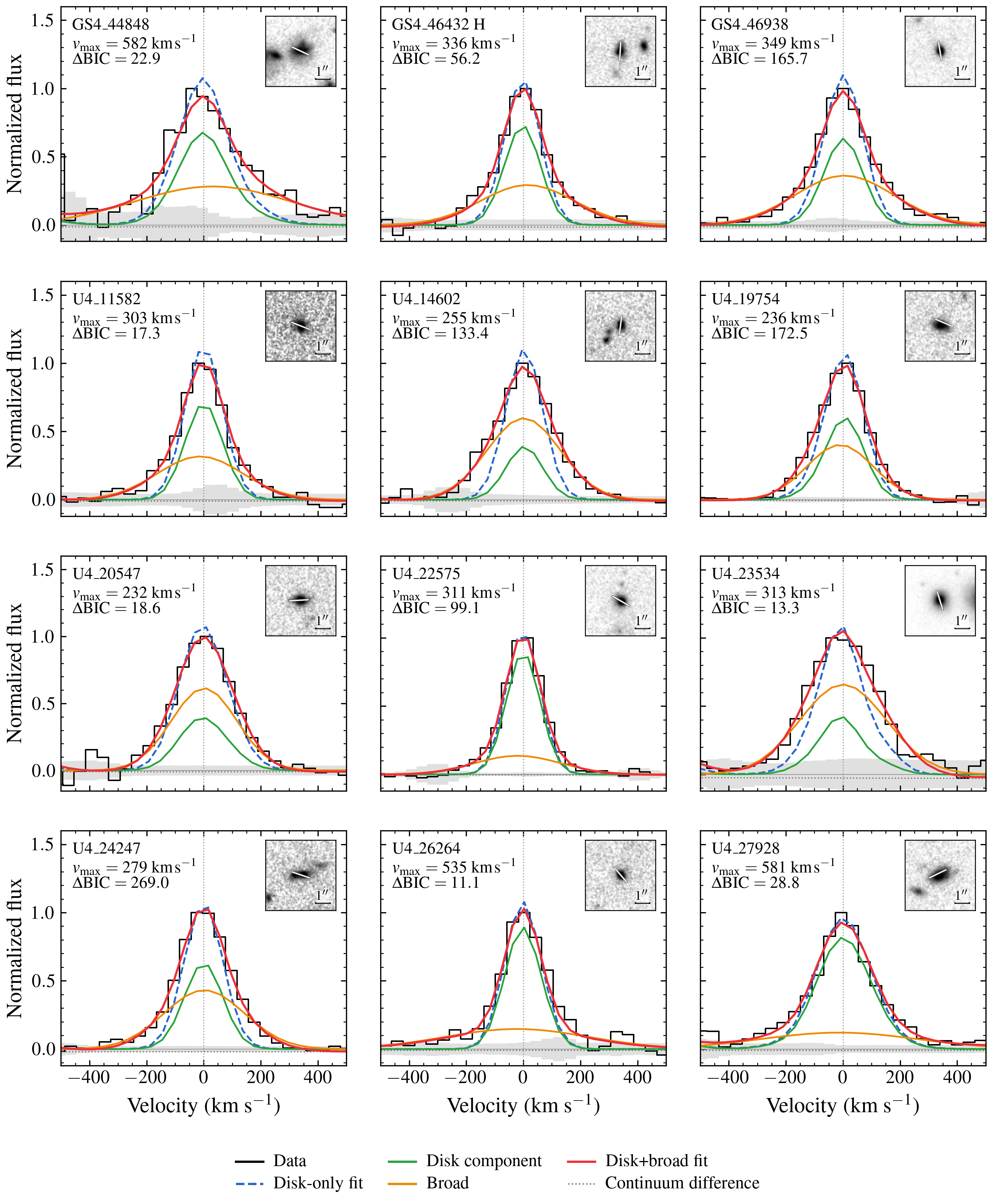}
\caption{(continued)}
\label{fig:appendix_spectra_4}
\end{figure*}

\begin{figure*}[p]
\centering
\addtocounter{figure}{-1}
\includegraphics[width=\textwidth,height=0.88\textheight,keepaspectratio]{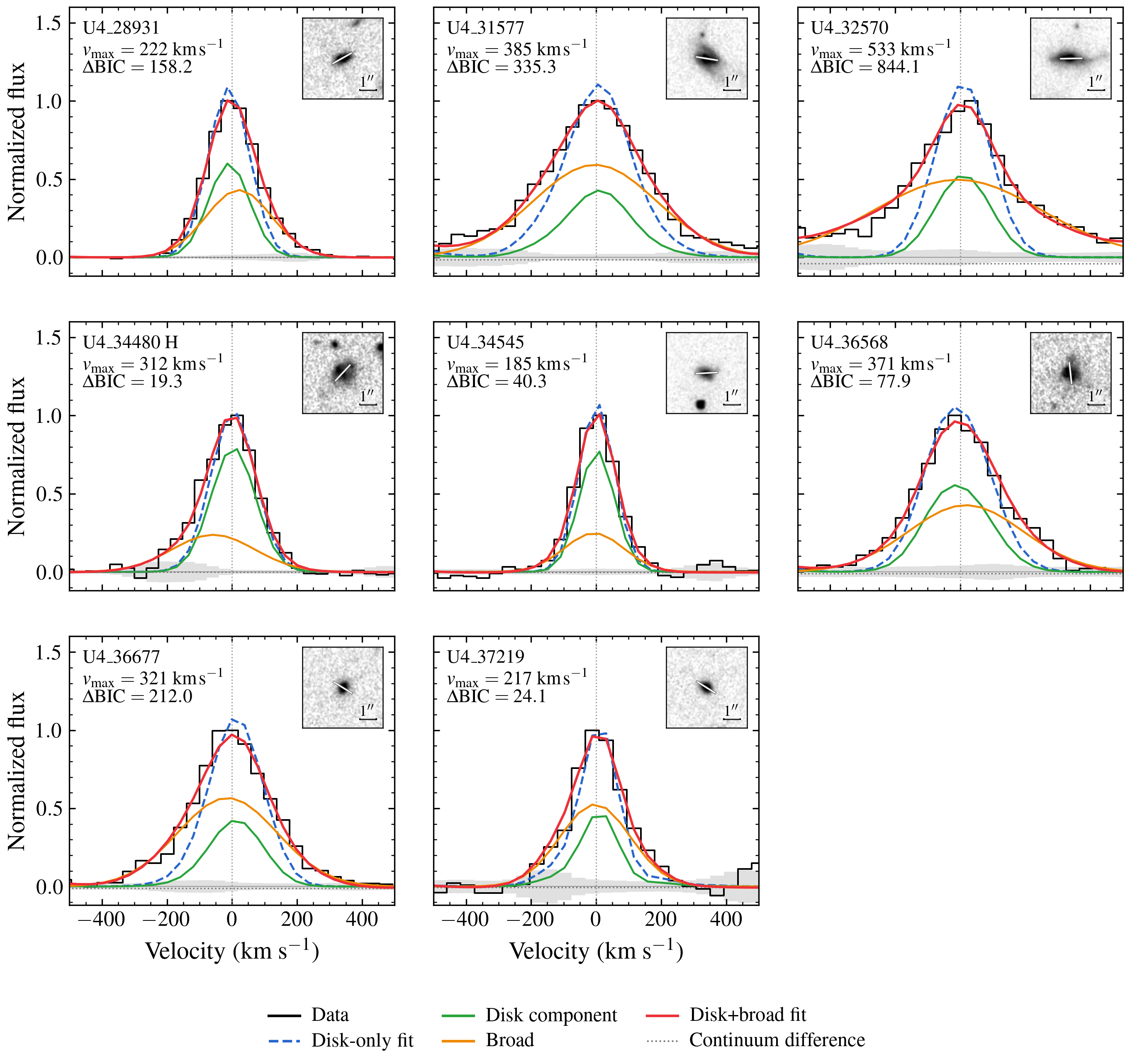}
\caption{(continued)}
\label{fig:appendix_spectra_5}
\end{figure*}

\bibliographystyle{aasjournal}
\clearpage
\end{document}